\documentclass[11pt, a4paper, logo, copyright]{googledeepmind}

\pdftrailerid{redacted}

\makeatletter
\renewcommand\bibentry[1]{\nocite{#1}{\frenchspacing\@nameuse{BR@r@#1\@extra@b@citeb}}}
\makeatother

\usepackage{kantlipsum, lipsum}
\usepackage{dsfont}
\usepackage{gdm-colors}
\usepackage[utf8]{inputenc}   
\usepackage{newunicodechar}   
\usepackage{amssymb}          
\usepackage{wasysym,marvosym}
\usepackage{placeins}

\usepackage[authoryear, sort&compress, round]{natbib}

\usepackage{bbding}
\usepackage[utf8]{inputenc} 
\usepackage[T1]{fontenc}    
\usepackage{hyperref}       
\usepackage{url}            
\usepackage{booktabs}       
\usepackage{nicefrac}       
\usepackage{microtype}      
\usepackage{amsmath}
\usepackage{graphicx}
\usepackage{multicol}
\usepackage[nameinlink]{cleveref}
\usepackage{bbm}
\usepackage{multirow}
\usepackage{soul}
\usepackage{float}
\usepackage{wrapfig}
\usepackage{blindtext}
\usepackage{tablefootnote}
\usepackage{amsfonts}
\usepackage[flushleft]{threeparttable}
\usepackage{colortbl}
\usepackage{mathtools,amssymb}
\usepackage{bm}
\usepackage{makecell}
\usepackage{caption}
\usepackage{capt-of}
\usepackage{array}
\usepackage{calc}      
\usepackage{caption}   
\usepackage{subcaption}  
\usepackage{xcolor,colortbl}
\usepackage[bottom]{footmisc}
\usepackage{amsmath,amssymb,booktabs,array,longtable}

\usepackage{xspace}

\newcommand{\eat}[1]{}

\crefformat{section}{\S#2#1#3}

\newcommand{\red}[1]{{\color{red}#1}} 

\definecolor{figNotePurple}{HTML}{7845A1}
\definecolor{lbcolor}{RGB}{13, 151, 175}

\newcommand{\method}{{AMScale-D}\xspace} 
\newcommand{\TT}{{In-Domain Teacher}\xspace} 
\newcommand{\DT}{{Streaming LFM Teacher}\xspace} 
\newcommand{\WT}{{Stationary LFM Teacher}\xspace} 

\graphicspath{{figures/}}

\title{\method Technical Report}

\renewcommand{\today}{}

\author{\large AMScale Team}

\begin{abstract}

Recent progress in large foundation models (LFMs) shows that scaling model parameters and training data can give rise to increasingly capable models and emergent abilities. 
This progress motivates a natural question for industrial recommendation: \textit{Can scaling industrial recommendation models unlock stronger recommendation capabilities? }
However, strict real-time inference requirements and serving costs prevent industrial recommender systems from directly deploying very large models, leaving the online model with a limited parameter budget. 
In this paper, we propose \textit{\underline{A}dvertising \underline{M}odel \underline{Scal}ing for Knowledge \underline{D}istillation} (AMScale-D), a comprehensive teacher--student distillation architecture that explores how to obtain stronger recommendation capability within practical serving constraints. 
We investigate three complementary scaling strategies to construct three distinct teachers. 
Specifically, we first explore model scaling in parameters, data, and features while keeping the architecture and training paradigm of the online-serving model unchanged, resulting in In-Domain Teacher. 
To alleviate label sparsity, we then incorporate data from multiple scenarios and investigate scenario scaling, resulting in Streaming LFM Teacher. 
To better capture users' long-term preferences, we replace the conventional streaming training paradigm with multi-epoch training, yielding Stationary LFM Teacher. 
We then develop a practical knowledge distillation framework that decouples teacher and student training and introduces multi-teacher auxiliary towers to ensure robust knowledge transfer. 
To further mitigate potential biases in teacher supervision, we incorporate a teacher debiasing module to calibrate teacher logits and introduce the adaptive Jensen-Shannon divergence (A-JSD) to improve the distillation objective. 
Finally, to facilitate more comprehensive knowledge transfer from teachers, we further introduce hidden-state distillation to exploit teachers' intermediate representations beyond logits-level supervision.
We conduct extensive experiments on real-world industrial advertising systems. Online A/B tests across five advertising scenarios demonstrate consistent GMV improvements ranging from 0.6\% to 4.3\%. Furthermore, progressively incorporating multi-teacher supervision, teacher debiasing, A-JSD, and hidden-state distillation increases the knowledge transfer rate from 37\% to 73\%, while improving the Student's AUC gain from 0.344 percentage points (pp) to 0.745 pp. 
These results demonstrate the effectiveness of AMScale-D in transferring complementary knowledge from multiple teachers to lightweight online-serving models under practical deployment constraints.

\noindent\includegraphics[width=\linewidth]{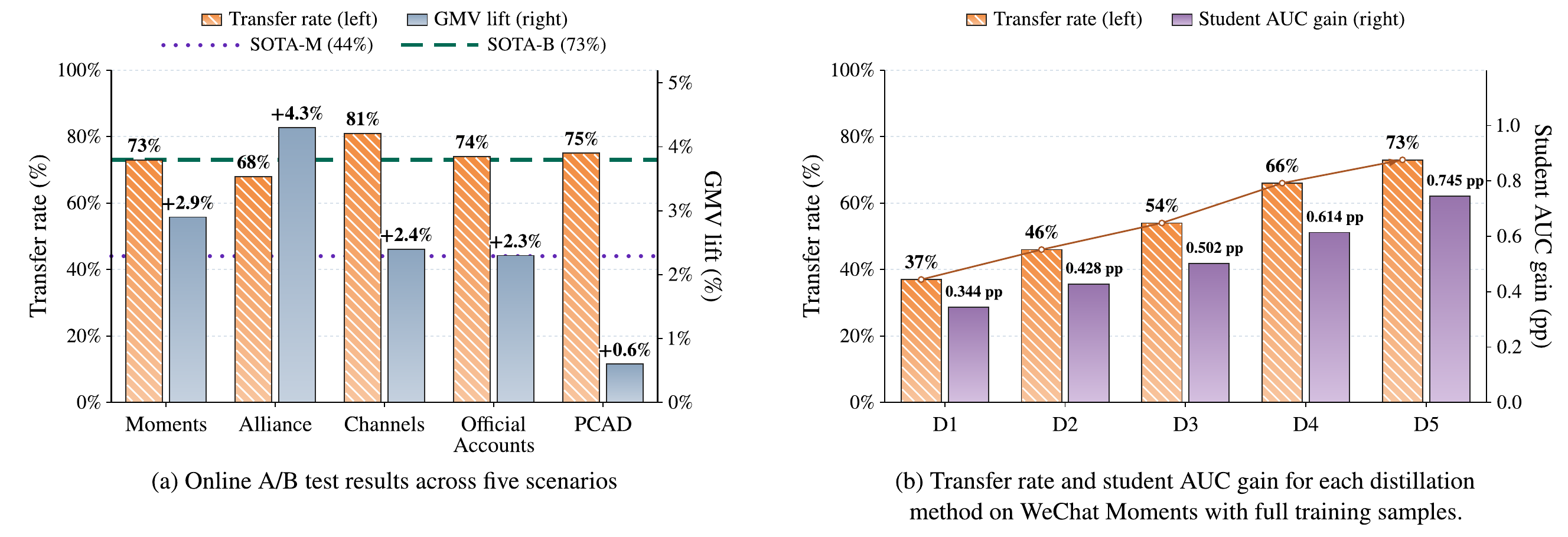}
\captionof{figure}{Online performance on five scenarios (a) and ablations (b).
Experiment IDs refer to Table~\ref{tab:distillation_configs}.
}
\label{fig:transfer_rate_gmv_abstract}

\end{abstract}

\begin{document}
\maketitle

\newpage
\setcounter{tocdepth}{2} 

\tableofcontents 

\newpage

\section{Introduction}
Advertising recommender systems (RecSys) serve as a fundamental infrastructure in the modern digital ecosystem, addressing the challenge of information overload by facilitating personalized information discovery~\citep{guo2021we,zhao2024recommender}.
Through modeling users' historical interactions and behavioral patterns, these systems infer individual preferences and identify potentially relevant items. 
This capability creates a mutual benefit for both users and service providers, making recommender systems a critical component of the business infrastructure of major technology companies such as Tencent~\citep{huang2015tencentrec,hu2025practice,yuan2022tenrec} and TikTok~\citep{ding2026rec,zhu2026usdb,zhu2025rankmixer,chai2025longer}.

\noindent
Meanwhile, the rapid development of large language models (LLMs) has revealed a compelling relationship between model scale and intelligence. 
As model parameters, training data, and computational resources increase, LLMs exhibit increasingly sophisticated capabilities, including emergent abilities that support complex reasoning and problem-solving. 
State-of-the-art models, such as the GPT family~\citep{achiam2023gpt}, and the DeepSeek family~\citep{liu2024deepseek,guo2025deepseek,xu2026deepseek,xu2026deepseek2}, have demonstrated their potential across a broad spectrum of applications, ranging from mathematical reasoning and software engineering to education and personal assistance.

\noindent
Motivated by the success of scaling in LLMs, an intriguing question is raised for industrial advertising recommender systems: \textit{\textbf{Can scaling industrial recommendation models unlock stronger recommendation capabilities, improve personalization quality, and ultimately provide better user experiences?}} 
Although scaling model parameters from the million-level to the billion-level (or beyond 10B) may lead to substantial performance improvements, such scaling introduces significant deployment challenges. 
In particular, industrial advertising and recommendation systems impose stringent real-time inference requirements, making the computational overhead and latency of directly serving billion-parameter models prohibitively expensive.

\noindent
Under strict system-level constraints on computational cost and model capacity, online-serving models inevitably operate with limited parameter budgets. Enhancing their modeling capabilities without substantially increasing serving costs is therefore a critical challenge. 
Knowledge distillation (KD) provides a promising solution by transferring knowledge from large-scale models to lightweight online-serving models~\citep{gou2021knowledge}, and recent industrial studies have begun to explore its potential~\citep{ding2026rec,recommendation2025external}.
For example, ExFM~\citep{recommendation2025external} constructs a trillion-parameter large foundation model (LFM) that provides external supervision to multiple online-serving models, with an Auxiliary Head and a Student Adapter designed to mitigate supervision bias and staleness.

\noindent
Despite these efforts, the potential of recommendation model scaling and knowledge distillation remains far from fully explored. 
Particularly, existing approaches primarily investigate knowledge transfer from a single large-scale teacher through output-level supervision, leaving considerable room for exploring diverse teacher scaling architectures and more sophisticated distillation mechanisms.
However, systematically scaling recommendation models beyond a single teacher requires addressing several fundamental challenges, particularly the sparsity of labels and the difficulty of capturing long-term user preferences under conventional streaming training paradigms:
\begin{itemize}[leftmargin=*]    
    \item \textbf{Sparse Supervision and Cross-Scenario Distribution Discrepancies.} Industrial recommendation tasks (e.g., predicted post-click conversion rate (pCVR)~\citep{rosales2012post,wen2020entire}) suffer from severe label sparsity. While users generate abundant click interactions with advertisements or products, actual conversion events remain relatively rare. 
    Incorporating behavioral data from multiple traffic scenarios, such as {WeChat Official Accounts, Moments, and Channels\footnote{\url{https://en.wikipedia.org/wiki/WeChat}}}, provides an opportunity to mitigate this sparsity. 
    Nevertheless, substantial distribution discrepancies across scenarios introduce additional challenges in effectively transferring and integrating cross-scenario knowledge.

    \item \textbf{Insufficient Modeling of Long-Term User Preferences.} Industrial recommender systems often adopt streaming training architectures, continuously consuming real-time data and updating model parameters at a second- or minute-level frequency. 
    This enables models to capture users' evolving interests in a timely manner and maintain recommendation freshness. 
    However, such online training paradigms may prioritize recent interactions, potentially limiting the model's ability to capture users' long-term preferences.
    
\end{itemize}

\begin{figure}
    \centering
    \includegraphics[width=0.99\linewidth]{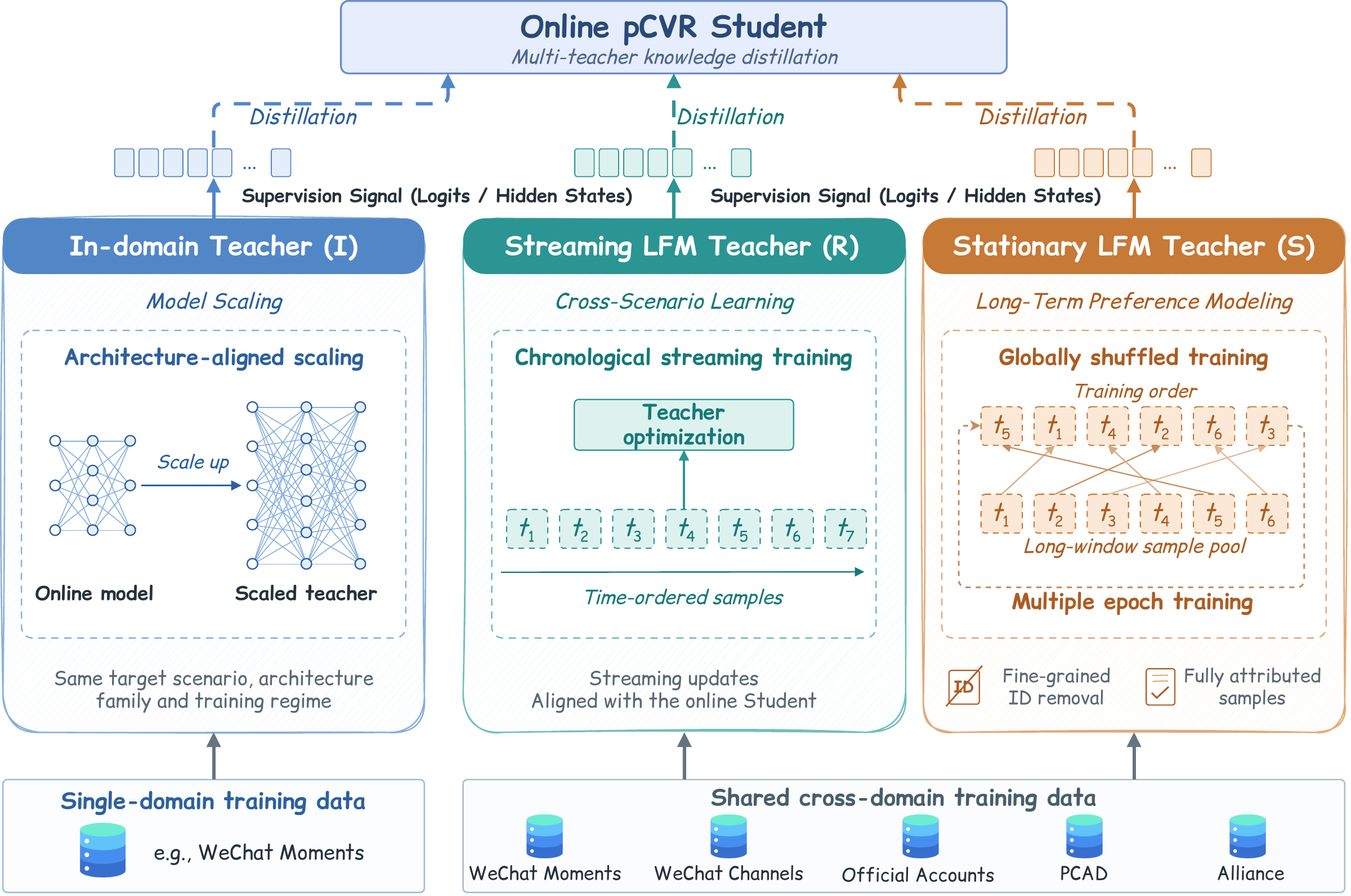}
    \caption{
    Overview of the proposed \method. \method constructs three complementary teacher models through distinct scaling strategies. 
    Specifically, the \TT (I) adopts architecture-aligned model scaling under the same training details as the student; 
    the \DT (R) leverages chronological cross-scenario training to enrich supervision signals and mitigate label sparsity; 
    and the \WT (S) employs globally shuffled cross-scenario data and multi-epoch training to capture long-term user preferences. 
    The three teachers provide complementary supervision signals, including logits and hidden representations, to enhance the online-serving student through knowledge distillation.
    }
    \label{fig:intro}
    \vskip -0.2in
\end{figure}

\noindent
To address this gap, as shown in Figure~\ref{fig:intro}, we propose the \textit{\underline{A}dvertising \underline{M}odel \underline{Scal}ing for Knowledge \underline{D}istillation} (\method), a comprehensive {teacher–student distillation} framework for systematically exploring model scaling and enabling practical and efficient deployment of enhanced recommendation capabilities in industrial advertising systems. 
Overall, \method adopts different model scaling strategies to construct three teacher models, namely \TT (I), all-scenario  \DT (R), and all-scenario \WT (S), and subsequently transfers their capabilities to an online-serving model through knowledge distillation. 
Specifically, we first investigate {model} scaling in industrial recommendation models under the same training scenario and training paradigm as the online-serving model. Through empirical studies, we establish the existence of scaling laws in recommender systems, yielding \TT (left part of Figure~\ref{fig:intro}). 
Next, to mitigate supervision sparsity, we construct \DT by leveraging training data from multiple scenarios, thereby enriching the available supervision signals and improving recommendation performance {(middle part of Figure~\ref{fig:intro})}. 
Furthermore, we move beyond conventional streaming training and adopt global data shuffling with multi-epoch training over the cross-scenario data, resulting in a \WT with an enhanced capacity to capture long-term user preferences {(right part of Figure~\ref{fig:intro})}. 
Finally, to bridge the gap between large foundation models and lightweight online-serving models, we investigate more sophisticated and practical knowledge distillation techniques, encompassing a multi-teacher distillation architecture, teacher debiasing, distillation loss refinement, hidden-state distillation, etc.
Our contributions are summarized as follows:
\begin{itemize}[leftmargin=*]
    \item First, we study three complementary model-scaling strategies for industrial recommender systems: scaling the model parameters, data, and features within the target scenario; training on data from multiple advertising scenarios; and globally shuffling cross-scenario data over multiple epochs to capture longer-term user preferences. These strategies produce an \TT, an all-scenario \DT, and a \WT, respectively.

    \item Second, we develop a practical distillation framework that transfers the complementary knowledge of these teachers to a lightweight online-serving student. 
    The framework decouples teacher and student training by pre-computing and caching teacher logits and quantized hidden representations, avoiding repeated teacher inference during student updates. 
    It uses teacher-specific auxiliary towers to absorb teacher supervision while keeping the serving head directly supervised by observed labels. 
    To mitigate potential biases in teacher supervision, we calibrate and fuse teacher predictions and refine the logits-level distillation objective using a sample-adaptive divergence. 
    We further transfer intermediate representations through hidden-state distillation, complemented by an additional in-batch contrastive objective, to improve knowledge transfer efficiency.

    \item Third, we evaluate \method through offline ablations, AUC transfer-rate experiments, and online A/B tests. 
    On four WeChat Moments conversion tasks, the full \method framework, incorporating all proposed components, achieves the highest overall AUC lift of 0.3404 pp.  
    The transfer-rate experiment on WeChat Moments demonstrates the effectiveness of both the proposed distillation components and multi-teacher supervision. Progressively enhancing the distillation framework, from logits-based distillation to loss refinement and hidden-state distillation, and expanding the teacher ensemble from R to R+S and then R+S+I, increases the AUC transfer rate from 37\% to 73\%.
    Online tests across five Tencent Ads pCVR scenarios yield positive GMV gains in every scenario, ranging from 0.6\% to 4.3\%. 
\end{itemize}

The rest of this report is organized as follows. Section~\ref{sec:preliminaries} provides an overview of Tencent's advertising recommendation scenarios, the architecture, and the training process of online-serving models. 
Then, we organize the proposed teacher–student distillation framework into two main components.
Section~\ref{sec:teachers} details model scaling of \TT, \DT training with cross-scenario data, and \WT training for long-term user preference modeling. 
Section~\ref{sec:distillation} introduces knowledge distillation techniques for transferring knowledge from multiple large-scale models to online-serving models. 
Section~\ref{sec:online_experiment} reports the online experimental results. Section~\ref{sec:related_work} reviews related industrial research, and Section~\ref{sec:conclusion} concludes the report.

\section{Preliminaries}
\label{sec:preliminaries}

\begin{figure}
    \centering
    \includegraphics[width=0.99\linewidth]{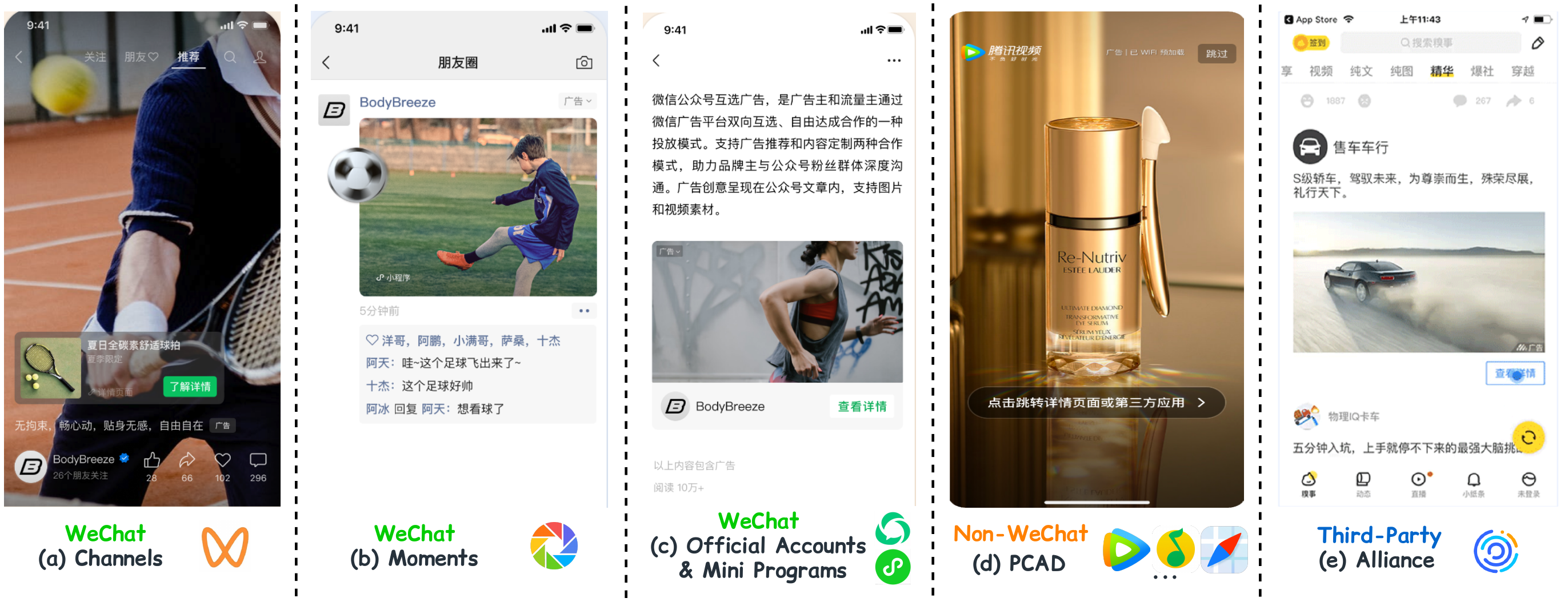}
    \caption{ 
    Advertising scenarios in Tencent Ads. The figure illustrates five representative traffic sources: (a) WeChat Channels, (b) WeChat Moments, and (c) WeChat Official Accounts and Mini Programs, which constitute WeChat-based traffic; (d) Tencent Platform and Content Advertising (PCAD), which covers non-WeChat Tencent platforms; and (e) third-party traffic through Tencent's advertising Alliance. This study focuses on pCVR prediction models across these advertising scenarios.
    }
    \label{fig:demo}
    \vskip -0.2in
\end{figure}

\noindent
As illustrated in Figure~\ref{fig:demo}, Tencent Ads encompasses diverse advertising scenarios with substantial variations in product design, advertising formats, user demographics, and behavioral patterns. 
These scenarios span multiple traffic sources, including WeChat-based traffic (e.g., WeChat Channels, Moments, and Official Accounts), Tencent Platform and Content Advertising (PCAD) outside the WeChat ecosystem (e.g., Tencent News, Tencent Video, and QQ Music), and third-party traffic through Tencent's advertising alliance (Alliance).
In each advertising scenario, the recommender system usually includes multiple individual prediction models, e.g., the predicted click-through rate (pCTR) model and the pCVR model. 
Our study focuses on the pCVR prediction model.
Given a user, a candidate ad, and the request context, the pCVR model is jointly trained to optimize dozens of conversion-related objectives, including some major goals, e.g., activation (\textbf{Activation}), placing an order (\textbf{Order}), submitting an appointment form (\textbf{Form}), and adding a corporate WeChat customer service account (\textbf{Contact}).

\begin{figure}[!t]
\centering
\includegraphics[width=\linewidth]{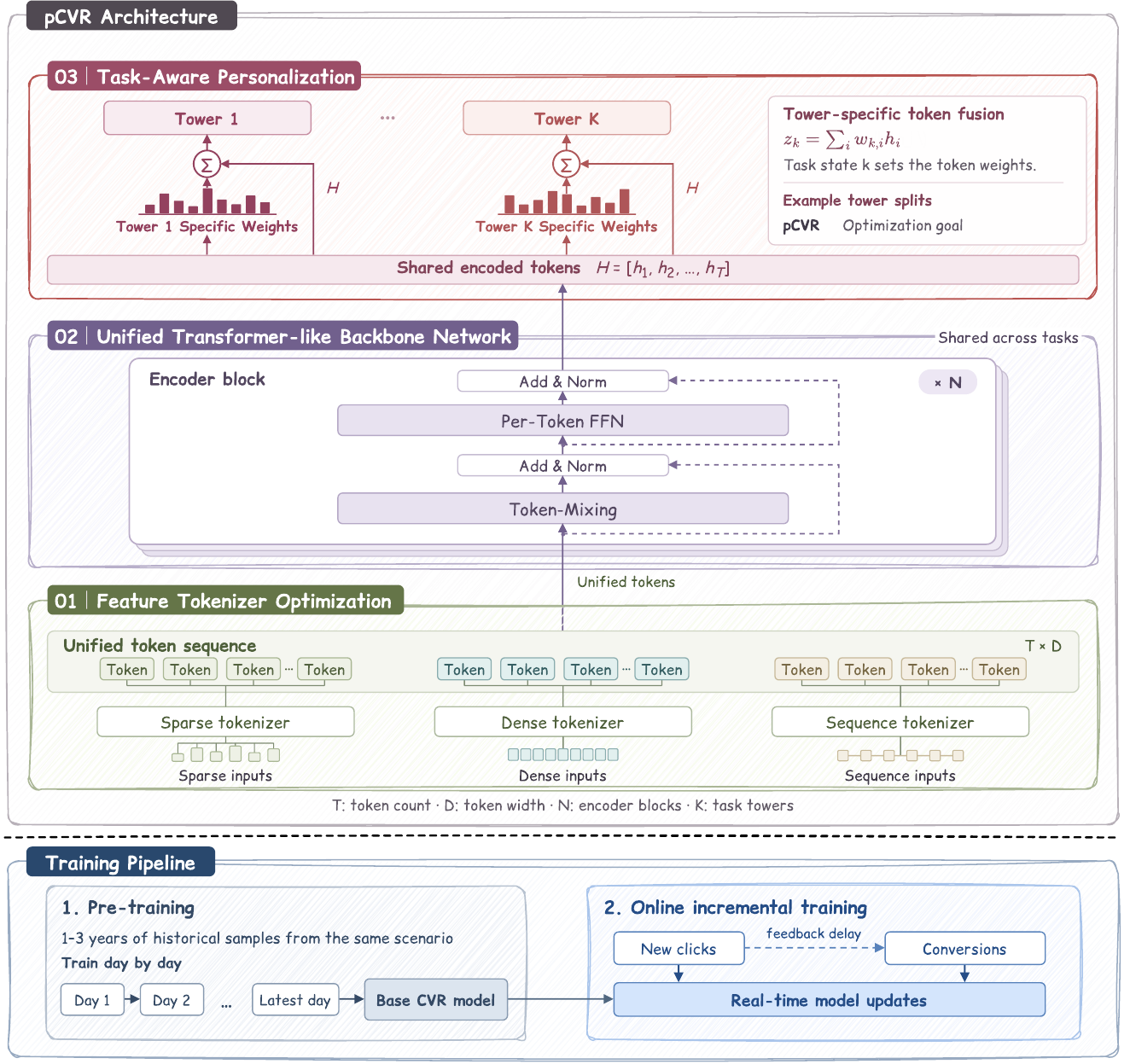}
\caption{Overview of the pCVR architecture and training pipeline. Top: the architecture of the pCVR model, where feature tokenizers map heterogeneous inputs to tokens, which are processed by a Transformer-like encoder and then combined by each task tower through a weighted sum. Bottom: the training pipeline, which consists of two stages: the model is pre-trained on historical data in the first stage and then updated in real time in the second stage.
}
\label{fig:arch}
\end{figure}

\noindent
Figure~\ref{fig:arch} illustrates the core architecture of the online-serving pCVR model, which adopts a shared-bottom multi-task learning design. 
The architecture consists of three main components: \textit{tokenization}, the \textit{backbone}, and the \textit{serving head}.

\noindent
\textbf{Input Features and Tokenization.}
The input features of the model generally fall into three categories: sparse features (including user, ad, cross, and context features), dense features (e.g., pre-trained embeddings), and sequential features.
These input features exhibit substantial heterogeneity, ranging from high-dimensional sparse ID features and variable-length behavioral sequences to dense pre-trained embeddings. 
Therefore, the first step is to transform these heterogeneous features into a standardized format that the model can process, with each resulting representation referred to as a token. This process is called tokenization. 

Different types of features require different tokenization strategies. 
For non-sequential sparse features, the model first randomly partitions heterogeneous features into multiple groups.
Within each group, feature embeddings are pooled separately for each feature and then concatenated. The resulting representations are subsequently projected into a unified shape to form the initial tokens that can be processed by the model backbone, as illustrated in Figure~\ref{fig:arch}.
Let $F_{\mathrm{raw}}$ be the number of features in each group, $N_{\mathrm{raw}}$ the number of tokens. 
After separation, the vector of each group has the dimension: 
\begin{equation}
d_{\mathrm{raw}} = d_{\mathrm{sp}}\frac{F_{\mathrm{raw}}}{N_{\mathrm{raw}}},\qquad
\boldsymbol{X}_{i,n}^{\mathrm{raw}} \in \mathbb{R}^{d_{\mathrm{raw}}},\quad n=1,\ldots,N_{\mathrm{raw}}.
\end{equation}
{where $\boldsymbol{X}_{i,n}^{\mathrm{raw}}$ denotes the raw representation obtained by pooling and concatenating the feature embeddings within the $n$-th group. }
The $n$-th representation $\boldsymbol{X}_{i,n}^{\mathrm{raw}}$ passes through a dedicated projection to form the initial token:
\begin{equation}
\boldsymbol{H}_{i,n}^{(0)} = \operatorname{LN}\!\left(\boldsymbol{X}_{i,n}^{\mathrm{raw}}\boldsymbol{W}_n^{\mathrm{tok}} + \boldsymbol{b}_n^{\mathrm{tok}}\right) \in \mathbb{R}^{d},
\label{eq:tokenization}
\end{equation}
where $\boldsymbol{W}_n^{\mathrm{tok}} \in \mathbb{R}^{d_{\mathrm{raw}}\times d}$ and $\boldsymbol{b}_n^{\mathrm{tok}} \in \mathbb{R}^{d}$ are the projection parameters for the $n$-th group.

For dense features, their embeddings are directly fed into an MLP to obtain the initial tokens, as formulated in Equation~\eqref{eq:tokenization}.
For sequential behavioral features, different models adopt different tokenization strategies depending on the advertising scenario. 
These strategies can be broadly categorized into three types. 
First, the behavioral sequences can be aggregated into fixed-length representations using target attention. 
Second, they can be grouped and merged, followed by a linear transformation to generate initial tokens. 
Third, following a MixFormer-like~\citep{huang2026mixformer} approach, the sequential features can interact with non-sequential tokens through attention-based cross-feature fusion.

\noindent
\textbf{Backbone.}
The backbone of the pCVR model adopts a Transformer-like ~\citep{vaswani2017attention, zhu2025rankmixer, jiang2026tokenmixer} structure with $D_{\mathrm{enc}}$ stacked layers. The $\ell$-th layer takes the token representation $\boldsymbol{H}_i^{(\ell-1)} \in \mathbb{R}^{N\times d}$ produced by the previous layer and updates it through inter-token interaction and per-token feature transformation, with layer normalization and residual connections:
\begin{align}
\boldsymbol{S}_i^{(\ell-1)} &= \operatorname{LN}\!\left(\boldsymbol{H}_i^{(\ell-1)} + \operatorname{TokenMix}\!\left(\boldsymbol{H}_i^{(\ell-1)}\right) \right), \nonumber \\
\boldsymbol{H}_i^{(\ell)} &= \operatorname{LN}\!\left( \boldsymbol{S}_i^{(\ell-1)} + \operatorname{FFN}_\ell \left(\boldsymbol{S}_i^{(\ell-1)} \right) \right). 
\end{align}
Here, $\operatorname{TokenMix}(\cdot)$ realizes inter-token interaction through a fixed channel rearrangement, FFN is a per-token gated feed-forward network, and LN denotes layer normalization. The entire stack preserves the token count and representation dimension, so the backbone can accept both the raw grouped tokens and tokens produced by other construction methods. The internal implementation of the backbone can follow various designs, which we do not elaborate here.

\noindent
\textbf{Serving Head.}
After obtaining the token representations $\boldsymbol{H}_i$ from the backbone, we can aggregate them via the task-specified weighted sum to obtain a sample-level representation $\boldsymbol{h}_i \in \mathbb{R}^{d_h}$. 
{As shown in the top part of Figure~\ref{fig:arch}}, this representation is then fed into several lightweight DNN towers (called serving heads) to estimate the conversion probabilities of the sample as $\boldsymbol{q}_i^{\mathrm{srv}} = S_\phi(\boldsymbol{h}_i)$, where $\phi$ denotes the task branch parameters.

\noindent
\textbf{Training Pipeline.}
{As shown in the bottom of Figure~\ref{fig:arch},} model training primarily consists of two stages: \textit{pre-training} and \textit{online incremental training}. 
During pre-training, the model is usually trained on one to three years of historical samples from the same scenario, following a day-by-day training procedure up to the most recent date. 
This stage establishes the model's fundamental capability for conversion rate prediction. 
Subsequently, to adapt to evolving user preferences and behavioral patterns, the online incremental training stage then continuously updates the model using newly observed clicks and conversions in real time, while accounting for the delay in conversion feedback~\citep{chapelle2014modeling}.


\section{Teacher Models Construction}
\label{sec:teachers}

In this section, we introduce the construction of three types of teacher models for distillation: the \TT ($\mathrm{I}$), the \DT ($\mathrm{R}$), and the \WT ($\mathrm{S}$). Figure~\ref{fig:intro} details the role and positioning of each teacher.
The \TT increases the model capacity while keeping the tasks, architecture, and training method identical to those of the target scenario of the student (Section ~\ref{sec:single}). 
The all-scenario \DT  extends the training samples to multiple ad scenarios to learn shareable behavior patterns (Section ~\ref{sec:dynamic}). The \WT also uses all-scenario data, but differs in sample order during training and in the parameter update period. It focuses on capturing long-term user interests and improving generalization, thereby covering long-term stable signals that downstream streaming training misses (Section ~\ref{sec:stable}).

\subsection{Model Scaling: \TT}\label{sec:single} %
Motivated by the emergent abilities enabled by LLM scaling, we first examine whether scaling up model parameters, training data, and features, while keeping the architecture unchanged, can improve recommendation performance. 
It is worth noting that the model scaling operations described in this section apply to all three teachers, and the subsequent sections focus exclusively on the distinctive characteristics of each teacher.
In this section, we introduce \TT, a teacher model that shares the same architecture, training scenario, and training procedure as the online-serving student and differs only in its larger parameter capacity and additional data and features.

\begin{figure}[t]
\centering
\includegraphics[
  width=0.99\linewidth]{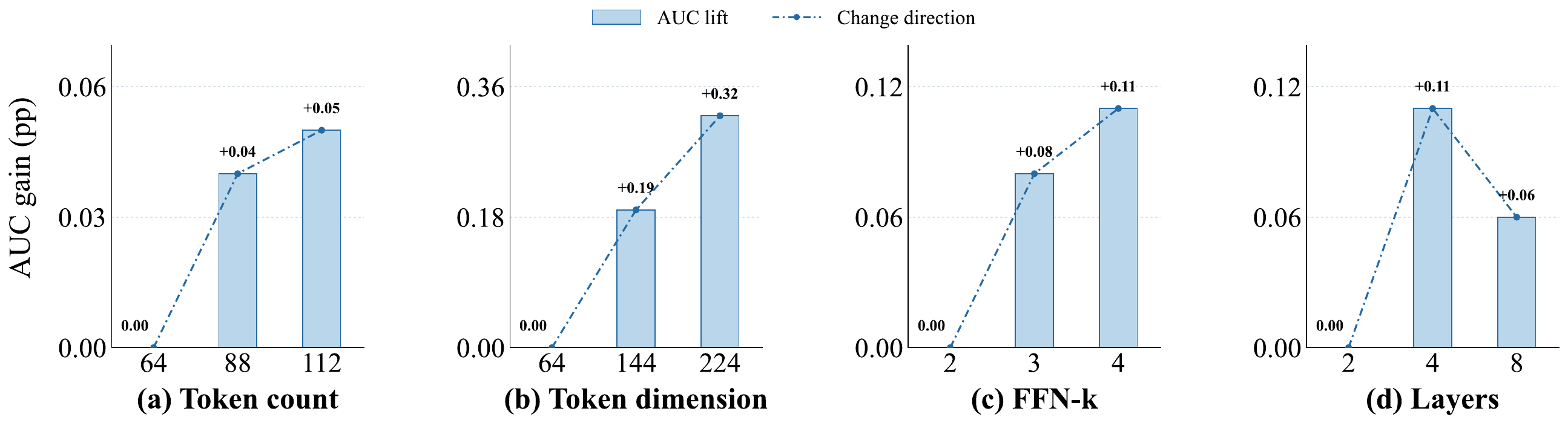}
\caption{
AUC gains from scaling individual architecture dimensions on WeChat Moments pCVR. Panels vary (a) token count, (b) token dimension, (c) the feed-forward network expansion factor, and (d) the number of encoder layers. Gains are measured in percentage points (pp) relative to the baseline setting in each panel. Increasing token dimension gives the largest gain (+0.32 pp), while increasing depth from four to eight layers reduces the gain.}
\label{fig:scaling}
\end{figure}

\subsubsection{Parameter Scaling}
\label{sec:parascaling}
We first investigate four basic strategies for scaling parameters by increasing the number of model parameters: 
a) increasing the number of tokens (Token Count), 
b) expanding the token embedding dimension (Token Dimension), 
c) scaling the hidden dimension of the FFN layers to $k$ times their input dimension (FFN-$k$), and 
d) increasing the number of layers (Layers).
We use the WeChat Moments online-serving model as the baseline to evaluate the effectiveness of different scaling strategies. The results of scaling the model along these four dimensions are presented in Figure~\ref{fig:scaling}. 
As shown in Figure~\ref{fig:scaling}, directly increasing the model parameters leads to substantial performance improvements in most cases; nevertheless, the magnitude of these improvements varies across scaling strategies.
Based on these experimental results, we make the following observations.
\begin{itemize}[leftmargin=*]
    \item Increasing the number of tokens from 64 to 88 and 112 improves AUC by only $0.04$ pp and $0.05$ pp, respectively, which shows clearly diminishing returns. This suggests that continuously increasing the number of tokens may not lead to sustained AUC improvements.
    \item Increasing the token dimension from 64 to 144 and 224 improves AUC by $0.19$ pp and $0.32$ pp, respectively, which are the largest gains among the four directions. 
    \item Increasing FFN-$k$ from 2 to 3 and 4 improves AUC by $0.08$ pp and $0.11$ pp, respectively. A similar diminishing trend in AUC improvement is also observed, consistent with the results of increasing the number of tokens.
    \item Network depth follows a rise-then-fall trend. Increasing the number of layers from 2 to 4 improves AUC by $0.11$ pp, whereas further increasing it to 8 reduces the gain to $0.06$. A moderate increase in depth helps the model build feature interactions layer by layer; however, deeper stacking lengthens the gradient propagation path and may weaken the effective updates of sparse embeddings in the bottom layers. As a result, the expressive capacity of the additional layers does not translate into better performance.
\end{itemize}

\begin{figure}[!htbp]
    \centering
    \includegraphics[width=0.65\linewidth]{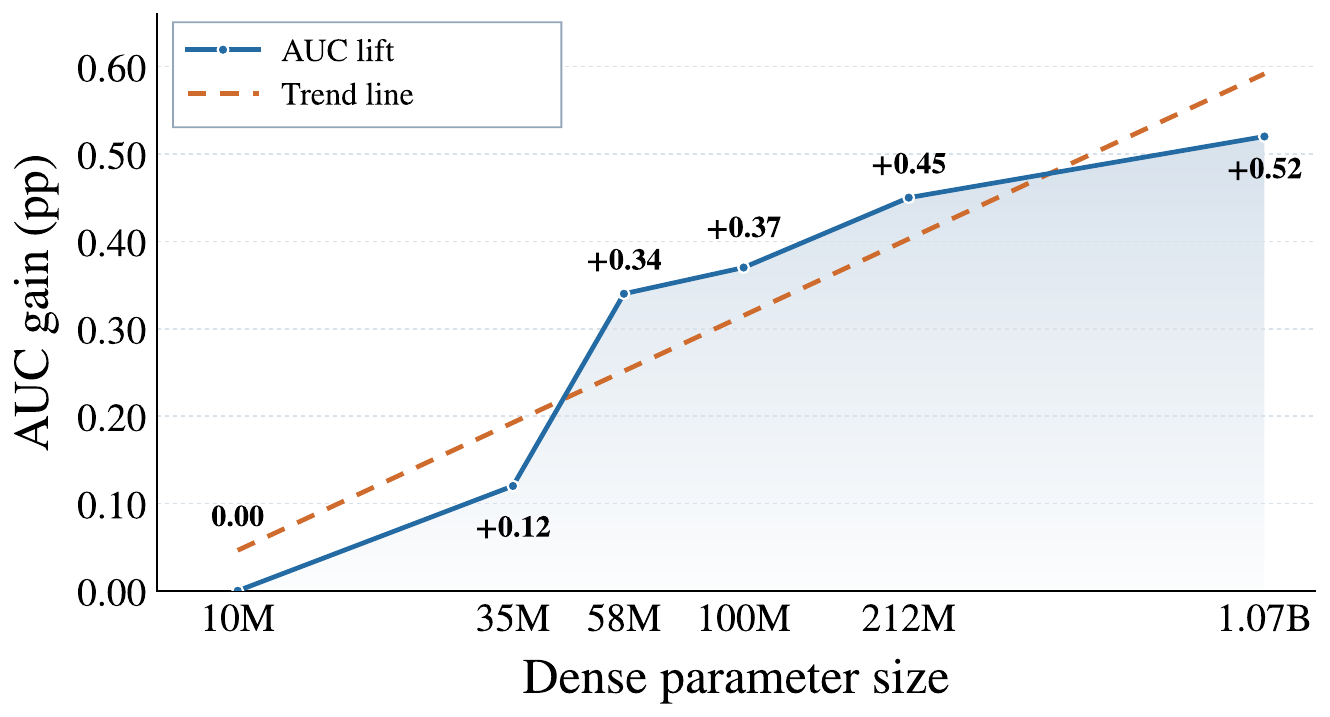}
    \caption{AUC gain as a function of dense parameter count on WeChat Moments pCVR. Gains are measured in percentage points relative to the model with 10M dense parameters. Blue markers show the measured gains, and the orange dashed line is a linear fit against the logarithm of parameter count. The largest tested model, with 1.07B dense parameters, gains 0.52 pp over the baseline.}
    \label{fig:dense_scaling}
\end{figure}

\noindent
Finally, we combine the four scaling strategies to conduct a comprehensive evaluation of model scaling, and the results are presented in Figure~\ref{fig:dense_scaling}. We observe a trend consistent with the scaling laws of LLMs: model performance continues to improve as the number of parameters increases. This finding suggests that model scaling is also applicable to industrial recommender systems and represents a promising approach to further enhancing recommendation capabilities.

\subsubsection{Data Scaling}
\label{sec:datascaling}
Beyond increasing model parameters, data scaling is another important approach to improving model performance. More training data generally allows a model to acquire more knowledge and, consequently, achieve better performance. 
To investigate the effect of data scaling, we train the model on varying amounts of data, ranging from 3.24B to 10.80B samples, and evaluate its AUC.
As shown in Figure~\ref{fig:data}, AUC increases monotonically as the training data increases. Training on 10.80B samples yields an AUC gain of 0.38 pp over the baseline trained on 3.24B samples. 
The results suggest that increasing the amount of training data can further improve the predictive performance of industrial recommender systems. 

\subsubsection{Feature Scaling}
\label{sec:featurescaling}
\begin{figure}[!htbp]
    \centering
    \begin{subfigure}[t]{0.48\linewidth}
        \centering
        \includegraphics[
            width=\linewidth,
        ]{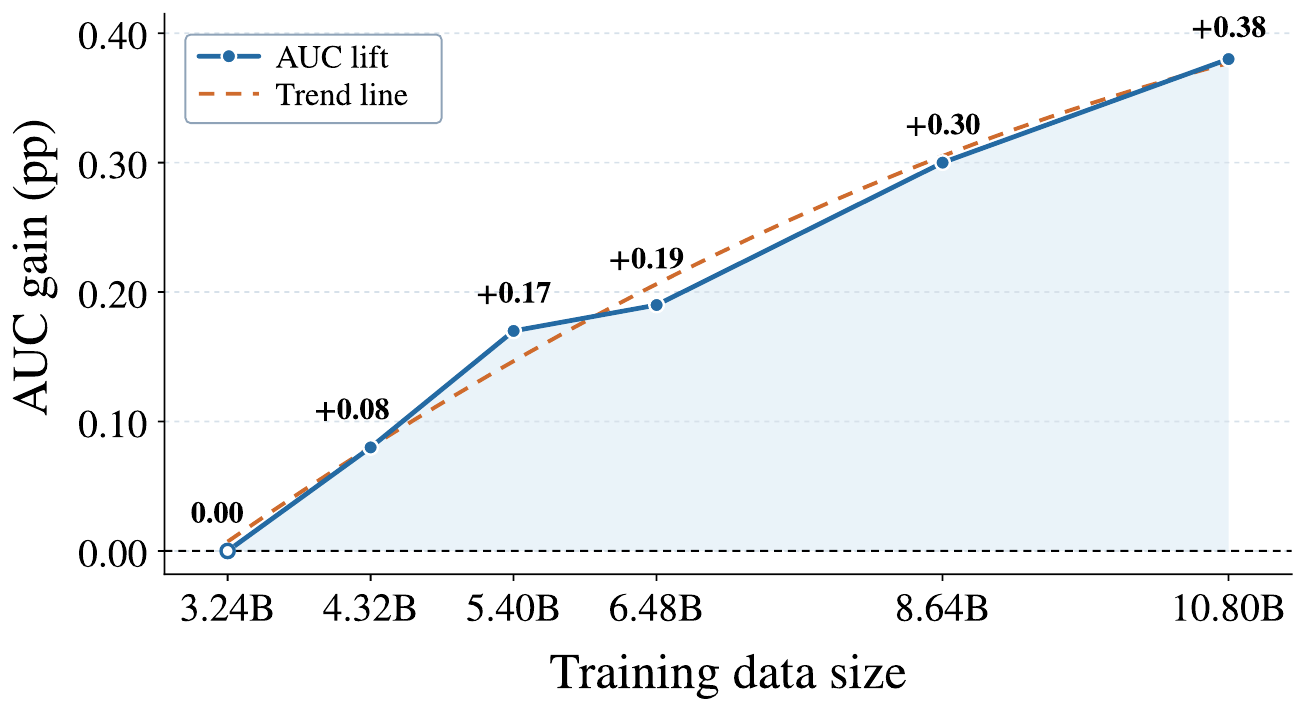}
        \captionsetup{justification=centering}
        \caption{Data scaling}
        \label{fig:data}
    \end{subfigure}
    \hfill
    \begin{subfigure}[t]{0.48\linewidth}
        \centering
        \includegraphics[
            width=\linewidth,
        ]{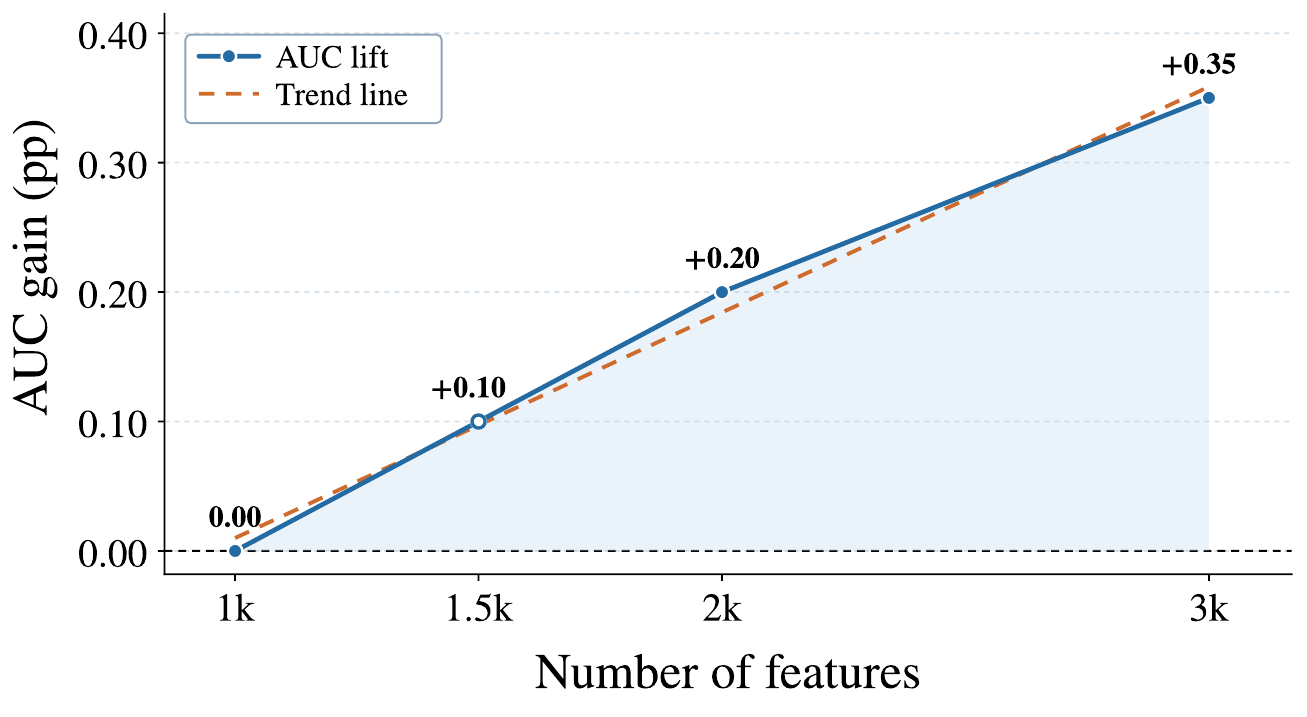}
        \captionsetup{justification=centering}
        \caption{Feature scaling}
        \label{fig:feat}
    \end{subfigure}

    \caption{
    AUC gains from increasing training data and input features. (a) Training data size: Increasing the sample count from 3.24B to 10.80B improves AUC by 0.38 pp over the baseline trained on 3.24B samples. The dashed line is a visual guide. (b) Input feature count: Expanding the feature set from 1,000 to 3,000 improves AUC by 0.35 pp over the 1,000-feature baseline.
    }
    \label{fig:data_feat}
\end{figure}

In addition to parameter scaling and data scaling, the number of features available to a model is another important factor affecting recommendation performance. A larger feature set generally provides more complementary information about users and advertisements, enabling the model to better capture user preferences. 
This motivates us to investigate how the number of input features affects model performance.
To this end, we evaluate the AUC of the teacher with different numbers of input features, ranging from 1K to 3K. 
The results are presented in Figure~\ref{fig:feat}. 
As the feature set expands to 1.5K, 2K, and 3K features, the AUC improves by +0.10 pp, +0.20 pp, and +0.35 pp, respectively. 
These results suggest that incorporating more features enables the teacher to better capture user behavioral patterns, thereby further improving recommendation performance.

\subsection{Cross-Scenario Learning: All-Scenario \DT}
\label{sec:dynamic}
Although increasing model parameters is a straightforward and effective way to enhance model capabilities, the availability of training data also plays a crucial role. In industrial advertising recommendation, particularly in pCVR prediction, models often face severe label sparsity. 
A large proportion of user clicks result in no conversions, making positive samples extremely scarce. Such an extreme class imbalance poses substantial challenges to model training.
To address this issue, we introduce \DT, which leverages data from multiple advertising scenarios to alleviate label sparsity and capture broader and more generalizable user interests. 
\DT learns from data across multiple scenarios, allowing it to capture behavioral patterns that are difficult to learn from target-scenario data alone. 
Distilling these patterns into the online-serving model complements the supervision provided by \TT.

\subsubsection{Architecture of \DT}
\label{sec:mmdl}
\begin{figure}[t]
\centering
\includegraphics[width=\linewidth]{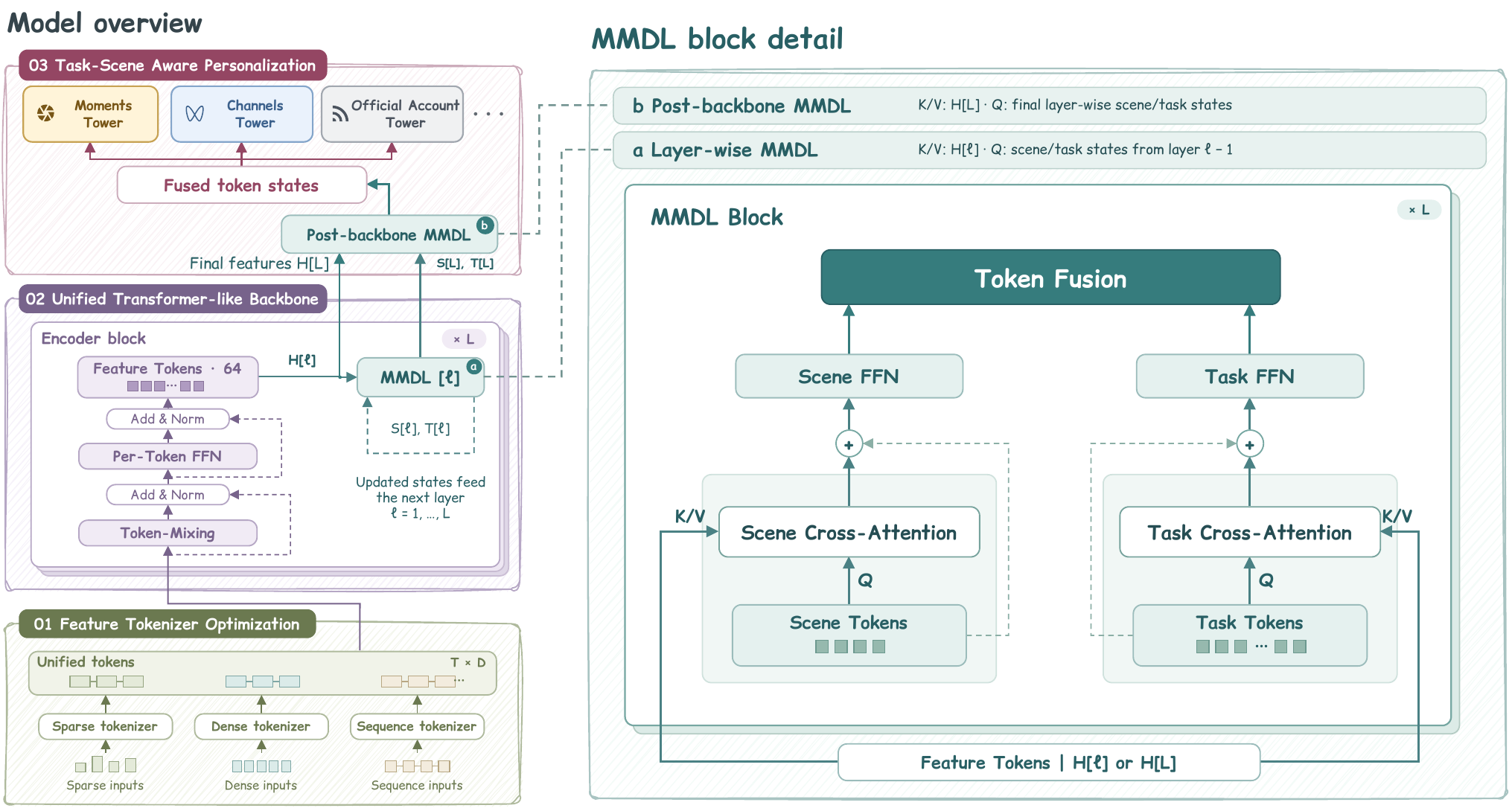}
\caption{
Architecture of the all-scenario \DT. The overall architecture is similar to that shown in Figure~\ref{fig:arch}, except for additional layer-wise and post-backbone MMDL blocks. Scene and task tokens are initialized using scenario and task conditioning information. Layer-wise MMDL updates the scene and task tokens through cross-attention to feature representations at each backbone layer. Post-backbone MMDL further refines the scene and task tokens through cross-attention to the final backbone feature representations. The updated scene and task states are then fused for prediction.
}
\label{fig:mmdl}
\end{figure}

Figure~\ref{fig:mmdl} illustrates the architecture of \DT, which adopts a similar feature-interaction backbone architecture as the online-serving model in Figure~\ref{fig:arch} and \TT.
However, to better capture information across different scenarios and tasks, we introduce an additional Multi-Scenario Multi-Task Distribution Learning (MMDL) module, as shown in the right part of Figure~\ref{fig:mmdl}.
Specifically, sparse, dense, and sequential features are tokenized and processed by a Transformer-like backbone to capture feature interactions. 
Then, MMDL generates scene and task tokens conditioned on scenario and task information, respectively.
These tokens then interact with the intermediate representations of the feature tokens through separate scene cross-attention and task cross-attention modules. 
Finally, the model produces pCVR predictions for different scenarios and tasks.

\paragraph{Initialization of Scene and Task Tokens}
In this subsection, we detail the construction of the scene and task tokens. The tokenization of all other features follows the same procedure as that of the online-serving model, which is detailed in Section~\ref{sec:preliminaries}. 
Given the context vector $\boldsymbol{c}_i$ of request $i$, the initial
token of each scenario and each task are generated from this context vector by a dedicated MLP:
\begin{equation}
\boldsymbol{H}_{i,s}^{\mathrm{sc},(0)} = \operatorname{MLP}^{\mathrm{sc}}_s(\boldsymbol{c}_i),\quad s=0,\ldots,S;
\qquad
\boldsymbol{H}_{i,j}^{\mathrm{task},(0)} = \operatorname{MLP}^{\mathrm{task}}_j(\boldsymbol{c}_i),\quad j=1,\ldots,T,
\end{equation}
where $s=0$ denotes the global token shared by all scenarios, $s=1,\ldots,S$ denote the
scenario-specific tokens, and $j$ indexes the $T$ conversion tasks within a scenario.
\paragraph{Cross-Attention of Scenarios and Tasks.} 
Let $\widetilde{\boldsymbol{H}}_i^{(\ell)}$ denote the output of the token-interaction block
of the backbone at layer $\ell$. The scenario stream and the task stream each take their own
tokens as the query and $\widetilde{\boldsymbol{H}}_i^{(\ell)}$ as the shared keys and
values, and perform cross-attention with independent parameters:
\begin{align}
\boldsymbol{H}_i^{\mathrm{sc},(\ell)} &= \boldsymbol{H}_i^{\mathrm{sc},(\ell-1)} + \operatorname{CrossAttn}^{\mathrm{sc}}_{\ell}\!\left(\boldsymbol{H}_i^{\mathrm{sc},(\ell-1)},\,\widetilde{\boldsymbol{H}}_i^{(\ell)},\,\widetilde{\boldsymbol{H}}_i^{(\ell)}\right),\\
\boldsymbol{H}_i^{\mathrm{task},(\ell)} &= \boldsymbol{H}_i^{\mathrm{task},(\ell-1)} + \operatorname{CrossAttn}^{\mathrm{task}}_{\ell}\!\left(\boldsymbol{H}_i^{\mathrm{task},(\ell-1)},\,\widetilde{\boldsymbol{H}}_i^{(\ell)},\,\widetilde{\boldsymbol{H}}_i^{(\ell)}\right),
\end{align}
The resulting tokens $\boldsymbol{H}_i^{\mathrm{sc},(L)}$ and
$\boldsymbol{H}_i^{\mathrm{task},(L)}$ are fused and then fed into the task towers, which predict the pCVR probability for each sample.

\subsubsection{Ablation Studies of MMDL}
In practical deployment, there are multiple ways to integrate the proposed MMDL module into the baseline backbone architecture illustrated in Figure~\ref{fig:arch}. 
To identify the most effective design, we conduct a comprehensive ablation study. 
Specifically, we consider the following four architectural variants:
\begin{itemize}[leftmargin=*]
    \item \textbf{Baseline}: The vanilla architecture shown in Figure~\ref{fig:arch}, without incorporating MMDL.
    \item \textbf{Post-backbone MMDL}: A single additional MMDL module is applied only to the output representations of the backbone.
    \item \textbf{Layer-wise MMDL}: An MMDL module is inserted at each backbone layer. Specifically, the feature representations produced during backbone feature interaction are fed into the corresponding MMDL module for cross-attention computation.
    \item \textbf{Hybrid MMDL}: MMDL modules are incorporated at every backbone layer as well as after the final backbone layer.
\end{itemize}
The architectural differences among these variants and their corresponding experimental results are summarized in Table~\ref{tab:mmdl_evolution}.
The results show that both layer-wise MMDL and post-backbone MMDL improve performance over the vanilla baseline, yielding AUC lifts of 0.14 and 0.08, respectively. 
This indicates that incorporating scene- and task-specific cross-attention at different stages of the backbone can effectively enhance feature interactions. 
Notably, layer-wise MMDL achieves a larger improvement than post-backbone MMDL, suggesting that performing cross-attention throughout the backbone is more effective than applying it only to the final representations. 
Furthermore, combining both designs in hybrid MMDL achieves the highest AUC lift of 0.16, outperforming layer-wise MMDL by an additional 0.02. 
These results suggest that the two integration strategies provide complementary benefits. 
Therefore, we adopt hybrid MMDL as the final architecture, incorporating MMDL modules at both intermediate backbone layers and the final backbone output.

\begin{table}[t]
\centering
\small
\setlength{\tabcolsep}{4pt}
\caption{Architectural evolution of \DT.
AUC lift is measured relative to the initial tower-based
configuration. }
\label{tab:mmdl_evolution}
\begin{tabular}{lccr}
\toprule
Configuration &
\shortstack{Layer-wise\\MMDL} &
\shortstack{Post-backbone\\MMDL} &
\textbf{AUC lift $\uparrow$} \\
\midrule
Vanilla baseline &  \ding{55} & \ding{55}  & 0.00 \\
Post-backbone MMDL   & \ding{55}  & \ding{51} & 0.08 \\
Layer-wise MMDL      & \ding{51} & \ding{55}  & 0.14 \\
Hybrid MMDL          & \ding{51} & \ding{51} & \textbf{0.16} \\
\bottomrule
\end{tabular}
\end{table}

\subsection{Long-Term Preference Modeling: All-Scenario \WT}
\label{sec:stable}
Although \DT alleviates the data sparsity issue of \TT by incorporating cross-scenario data, both \DT and \TT follow the conventional streaming training paradigm, namely, pre-training followed by online incremental training, as shown in the bottom part of Figure~\ref{fig:arch}.
Since the models are continuously updated using recently generated click and conversion data, this training paradigm enables them to effectively capture real-time changes in user interests. 
However, as illustrated in Figure~\ref{fig:future}, streaming-trained models tend to prioritize users' recent behavioral patterns over their persistent and more generalizable long-term interests. Consequently, once model updates are suspended, their predictive performance deteriorates rapidly.

\noindent
To overcome this limitation, we introduce the all-scenario \WT, which adopts a distinct training paradigm. 
Specifically, it combines global data shuffling over long-window, fully attributed samples, fine-grained ID feature pruning, and multiple training epochs over the same data window.
These strategies enable \WT to better capture persistent user preferences while providing complementary knowledge to \TT and \DT for subsequent distillation into the online-serving model.

\subsubsection{Training Details of \WT}
\label{sec:stabletrain}
\noindent
In this section, we focus on the training procedure of \WT. Specifically, unlike \TT and \DT, which are trained chronologically, \WT is trained on a long historical data window with globally shuffled samples.

\paragraph{Training with Shuffled Samples.}
First, \WT leverages historical data spanning a two-year window, with all samples globally shuffled before training to improve its modeling of long-term user preferences. 
By disrupting the chronological order of the training samples, this strategy reduces the model's bias toward recent observations and encourages it to capture more persistent user preference patterns. 
Furthermore, only fully attributed samples are retained for training, while samples with pending attribution are excluded. 
This prevents positive conversions that have not yet been observed from being mistakenly treated as negative samples, thereby effectively eliminating the potential label noise.

\paragraph{Fine-Grained ID Pruning.}
Since \WT relies on fully attributed samples for training, its update cycle is typically longer than that of \TT and \DT.
Consequently, it must provide reusable distillation signals to the online-serving model across the long intervals between updates, making its generalization capability particularly important.
Specifically, even when unseen or infrequently observed behavioral patterns emerge during these intervals, \WT is expected to produce accurate pCVR predictions.
To this end, \WT should maintain accurate pCVR predictions without relying excessively on fine-grained ID features.
Therefore, during \WT training, we discard fine-grained features from the input samples.
This encourages \WT to predict from more general behavioral patterns, remaining effective when unseen IDs emerge between updates and providing more stable, generalizable distillation signals to the online-serving model.

\paragraph{Multi-Epoch Training.}
Since \WT is trained on globally shuffled data with fine-grained ID features removed, training each sample only once, as in conventional streaming training, may be insufficient for the model to capture and retain users' long-term behavioral patterns. 
We therefore adopt a multi-epoch training strategy, repeatedly training the model over the same dataset for multiple epochs. 
Then, following multi-epoch training on the shuffled two-year historical dataset, the model undergoes monthly updates, with each update shifting the training window forward by one month while retaining approximately one year of historical data.

\subsubsection{Evaluation of \WT}
\label{sec:stableeval}
\noindent
We evaluate \WT from two perspectives: (1) the ranking performance on future samples, which reflects how its performance decays after updates stop; 
and (2) the ranking performance on previously seen historical samples, which reflects its ability to model the historical interests of users.

\paragraph{Ranking Performance on Future Samples.}
We take the fixed 1.2B \WT and a downstream pCVR online-serving model that stopped updating at the same time, and neither model is updated during the evaluation period.

For each of the two models whose updates have been suspended, we compute the average AUC change across four core business tasks (i.e., Activation, Order, Form, and Contact, as mentioned in Section~\ref{sec:preliminaries}), using each model's initial AUC as its respective reference point. 
Both curves therefore start at zero, and their subsequent trajectories reflect the degradation in model performance over time after updates are suspended.

\begin{figure}[!htbp]
    \centering
\begin{subfigure}[t]{0.49\linewidth}
    \centering
    \includegraphics[
        width=\linewidth,
    ]{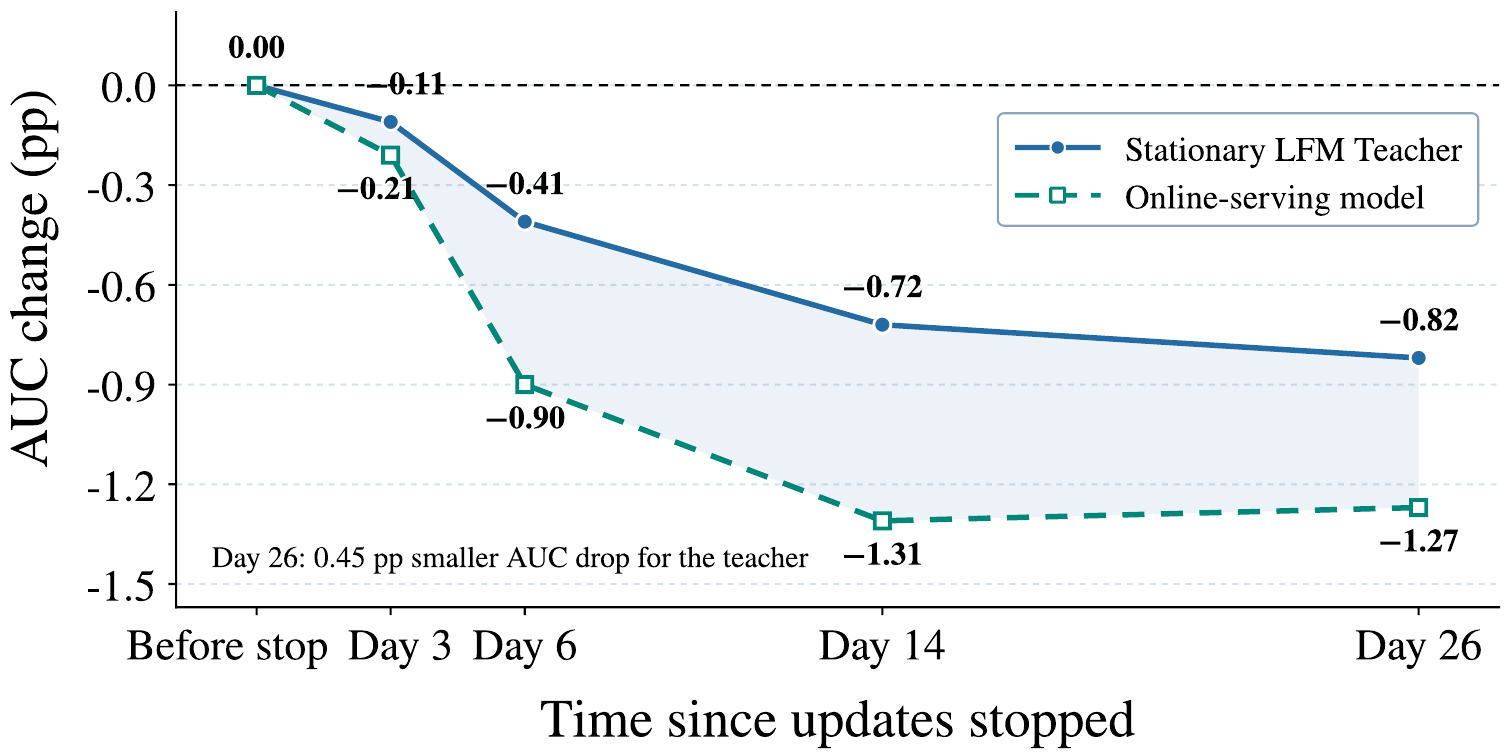}
    \captionsetup{justification=centering}
    \caption{Future slices}
    \label{fig:future}
\end{subfigure}
\hfill
\begin{subfigure}[t]{0.49\linewidth}
    \centering
    \includegraphics[
        width=\linewidth,
    ]{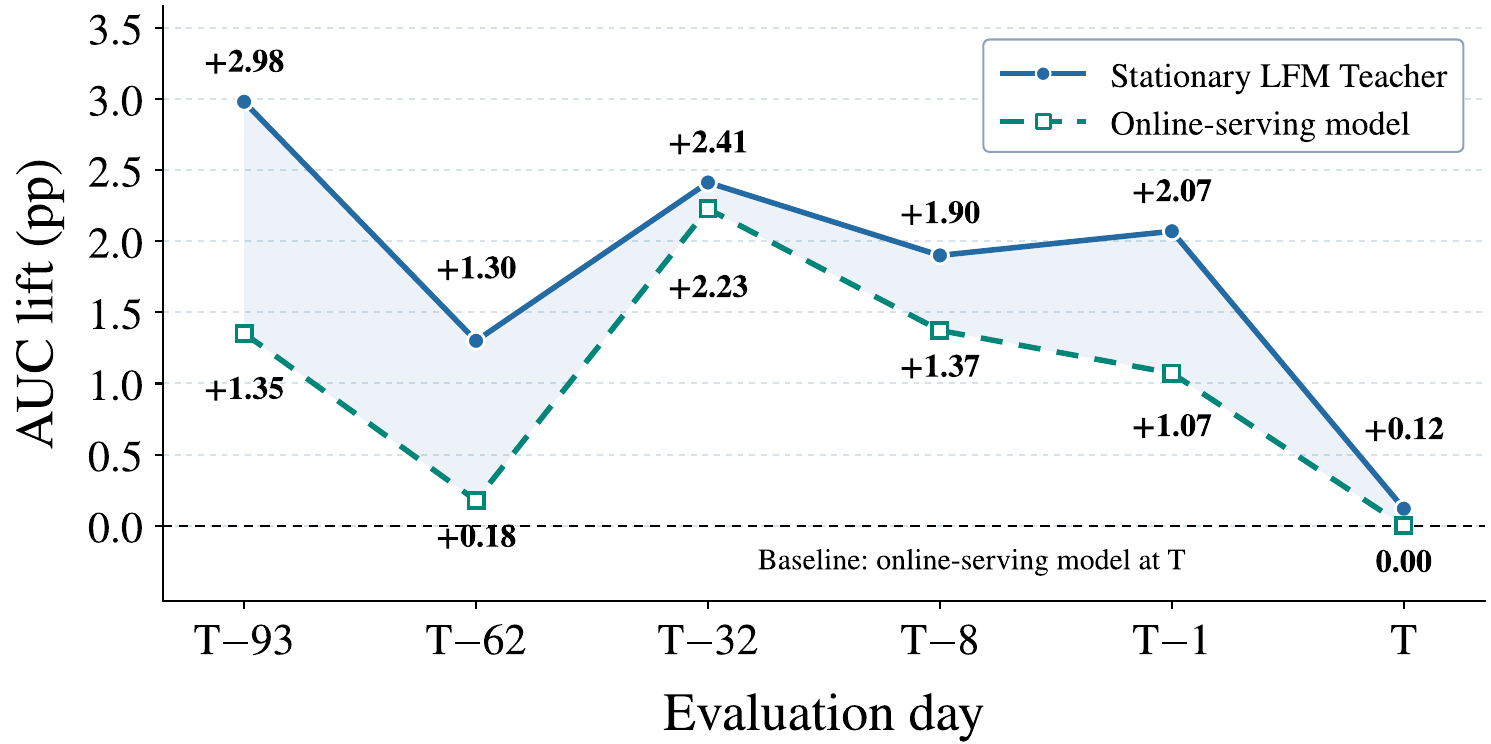}
    \captionsetup{justification=centering}
    \caption{Historical slices}
    \label{fig:hist}
\end{subfigure}

    \caption{
AUC comparison of the 1.2B \WT and the downstream model
(the target scenario's online-serving pCVR model for moment).
(a) On future slices, each model's AUC change is measured from its own AUC at the shared update cutoff.
(b) Both models are trained through day $T$ and evaluated on earlier
dates and on day $T$. Both curves are plotted relative to the
downstream model's AUC on day $T$.
}
    \label{fig:hist_future}
\end{figure}

\noindent
As shown in Figure~\ref{fig:future}, \WT exhibits a smaller drop in AUC lift than the concurrently stopped online-serving model at every subsequent observation point.
At the end of the evaluation, the AUC lift of \WT drops by $0.82$\,pp, compared with $1.27$\,pp for the concurrently stopped online-serving model, which corresponds to a difference of $0.45$\,pp.
This suggests that \WT effectively captures longer-term user preferences, enabling more robust predictions that are less susceptible to performance degradation over time.

\paragraph{Ranking Performance on Historical Samples.}
To investigate the differences in historical data fitting between global-shuffle training and sequential online training, we compare the fixed 1.2B \WT with the frozen online-serving model in terms of their average AUC across four core business tasks (i.e., Activation, Order, Form, and Contact, as mentioned in Section~\ref{sec:preliminaries}) on historical samples. 
As shown in Figure~\ref{fig:hist}, \WT consistently outperforms the sequentially trained online-serving model across all five historical evaluation dates, with average AUC lifts ranging from $+0.18$ pp to $+1.63$ pp. On the recent reference date, the corresponding lift is $+0.12$ pp.
This result suggests that \WT has a stronger capacity to retain historical information, allowing it to provide complementary knowledge to the online-serving model, which is more adapted to the recent data distribution.

\subsection{Summary of Teachers and Teacher--Student Discrepancy}
\label{sec:teacher_student_mismatch}

\textbf{Summary of Teachers.} We summarize the differences among the three teachers in Table ~\ref{tab:teacher_comparison}. The three teachers are designed to provide complementary supervision to the student.
\TT scales up the student architecture within the target scenario while retaining the student's training procedure.
\DT and \WT both train on data from multiple scenarios but use different training strategies.
\DT is pretrained on chronologically ordered samples and then updated in real time to track changes in recent traffic. 
By contrast, \WT is different from \DT in the following aspects. i) It is pretrained by iteratively initializing the sparse embeddings and reusing the hidden dense parameters for multiple epochs. ii) The training samples in \WT are fully attributed samples by randomly shuffling from a long historical time window. iii) Fine-grained ID features are removed to promote the modeling of persistent user preferences, with monthly model updates.

\begin{table}[htbp]
\centering
\small
\caption{Key design choices of the three teachers.
For binary choices, \ding{51} indicates selection and
\ding{55} indicates non-selection.}
\label{tab:teacher_comparison}
\setlength{\tabcolsep}{4pt}
\renewcommand{\arraystretch}{1.12}

\begin{tabularx}{\linewidth}{@{}l
    >{\hsize=1.2\hsize\linewidth=\hsize\raggedright\arraybackslash}X|
    >{\hsize=0.5\hsize\linewidth=\hsize\centering\arraybackslash}X
    >{\hsize=0.7\hsize\linewidth=\hsize\centering\arraybackslash}X
    >{\hsize=0.8\hsize\linewidth=\hsize\centering\arraybackslash}X@{}}
\toprule
\multirow{3}{*}{\textbf{Category}} & \multirow{3}{*}{\textbf{Design choice}}
    & \textbf{\TT} & \textbf{\DT} & \textbf{\WT} \\
&   & {\scriptsize Model Scaling}
    & {\scriptsize Cross-scenario Learning}
    & {\scriptsize Long-term preference} \\
\midrule
\multirow{3}{*}{\textbf{Training}} & Multi-scenario training
    & \ding{55} & \ding{51} & \ding{51} \\
& Multi-epoch training
    & \ding{55} & \ding{55} & \ding{51} \\
& Streaming training
    & \ding{51} & \ding{51} & \ding{55} \\
\midrule
\multirow{2}{*}{\textbf{Samples}} & Fully attributed samples
    & \ding{51} & \ding{51} & \ding{51} \\
& Incomplete attributed samples
    & \ding{51} & \ding{51} & \ding{55} \\
\midrule
\textbf{Features} & Fine-grained ID feature pruning
    & \ding{55} & \ding{55} & \ding{51} \\
\midrule
\textbf{Updates} & Model updates
    & Online & Online & Monthly \\
\bottomrule
\end{tabularx}
\end{table}

\noindent
\textbf{Teacher--Student Prediction Bias Discrepancy.} The previous sections mainly focus on the AUC of the teachers. While AUC measures how well a model captures a user's preference for a candidate ad, prediction bias directly affects bidding fairness. In general, a teacher with high bias may transfer its bias to the student through distillation. We therefore further examine the prediction bias of the three teachers in Table~\ref{tab:teacher_bias}. As shown in Table~\ref{tab:teacher_bias}, the in-domain teacher's overall bias is close to the student's ($-1.88\%$ versus $-1.90\%$), whereas the Streaming and Stationary LFM Teachers exhibit heavy overall biases of $+23.28\%$ and $+21.29\%$, respectively.
The discrepancy is particularly pronounced for Contact, where the prediction biases of the two LFM teachers reach $+66.22\%$ and $+63.81\%$, compared with $-1.15\%$ for the student.

\begin{table*}[t]
\centering
\small
\caption{Prediction bias of top optimization goals on Wechat Official Accounts.
}
\label{tab:teacher_bias}
\setlength{\tabcolsep}{3.5pt}
\renewcommand{\arraystretch}{1.12}
\begin{tabular*}{0.6\linewidth}{@{\extracolsep{\fill}}lrrrr@{}}
\toprule
& \multicolumn{4}{c}{Bias (\%)} \\
\cmidrule(lr){2-5}
Model & Order & Form & Contact & Overall \\
\midrule
Student            & -2.49 & -2.07 & -1.15  & -1.90 \\
In-domain Teacher  & -2.18 & -3.44 & -0.02  & -1.88 \\
Streaming Teacher  & +1.88 & +1.74 & +66.22 & +23.28 \\
Stationary Teacher & +0.40 & -0.33 & +63.81 & +21.29 \\
\bottomrule
\end{tabular*}
\end{table*}

\begin{figure*}[t]
\centering
\includegraphics[width=0.8\textwidth]{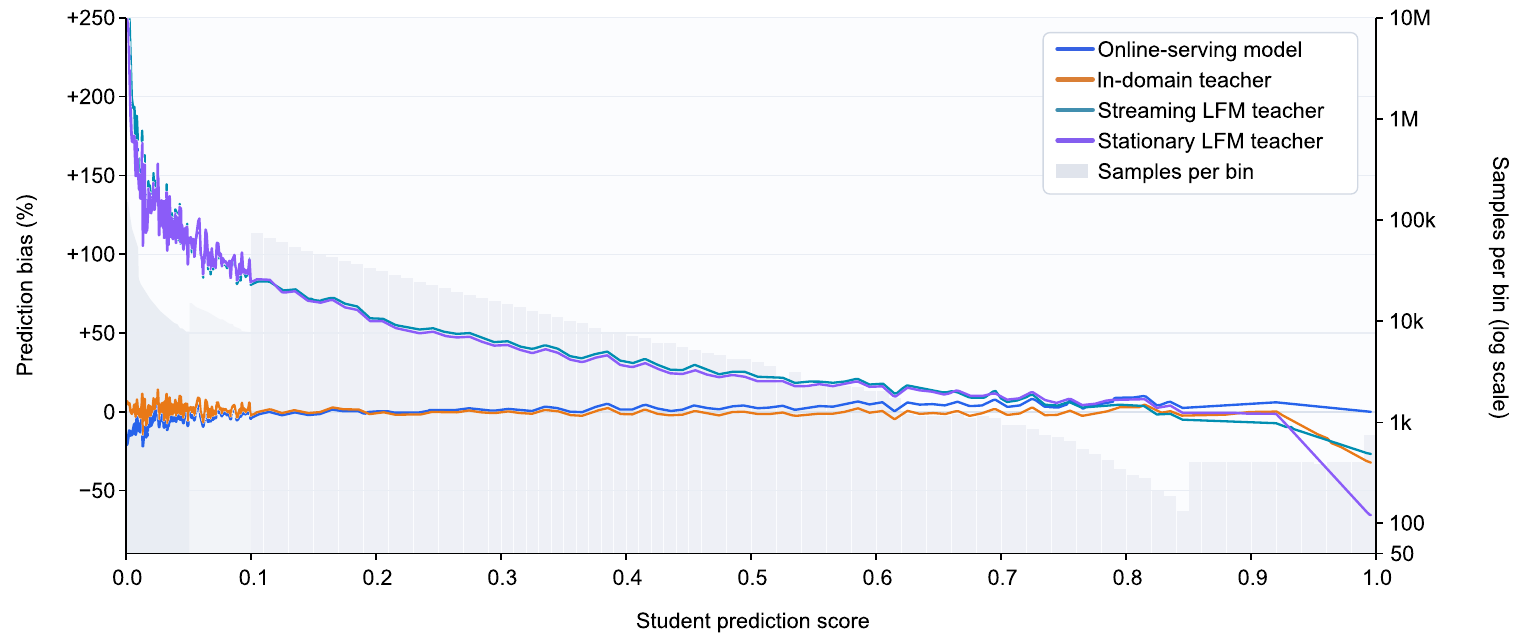}
\caption{Prediction bias of the online-serving model and three teacher models of the Contact Optimization goal on Official Accounts. All models are evaluated on the same buckets, defined by the online-serving model’s predicted scores. The left y-axis shows prediction bias (\%), and the right y-axis shows the sample count per bucket (gray bars) on a logarithmic scale.}
\label{fig:teacher_student_bias}
\end{figure*}

\noindent
\textbf{Bucket-Level Prediction Bias.} Taking the Contact objective as an example, we further partition the model scores into buckets to analyze the prediction bias at a finer granularity; the results are shown in Figure~\ref{fig:teacher_student_bias}. Because of the multi-scenario training data and the different update mechanisms, the biases of the \DT{} and \WT{} differ substantially from that of the downstream baseline across score buckets, and applying conventional distillation in this setting tends to make the student diverge. We therefore improve the distillation method along three directions, namely the model architecture, the distillation loss, and the distillation content. We describe these three directions in the next section.

\section{Knowledge Distillation}\label{sec:distillation}
\begin{figure}[!t]
    \centering
    \includegraphics[width=0.99\linewidth]{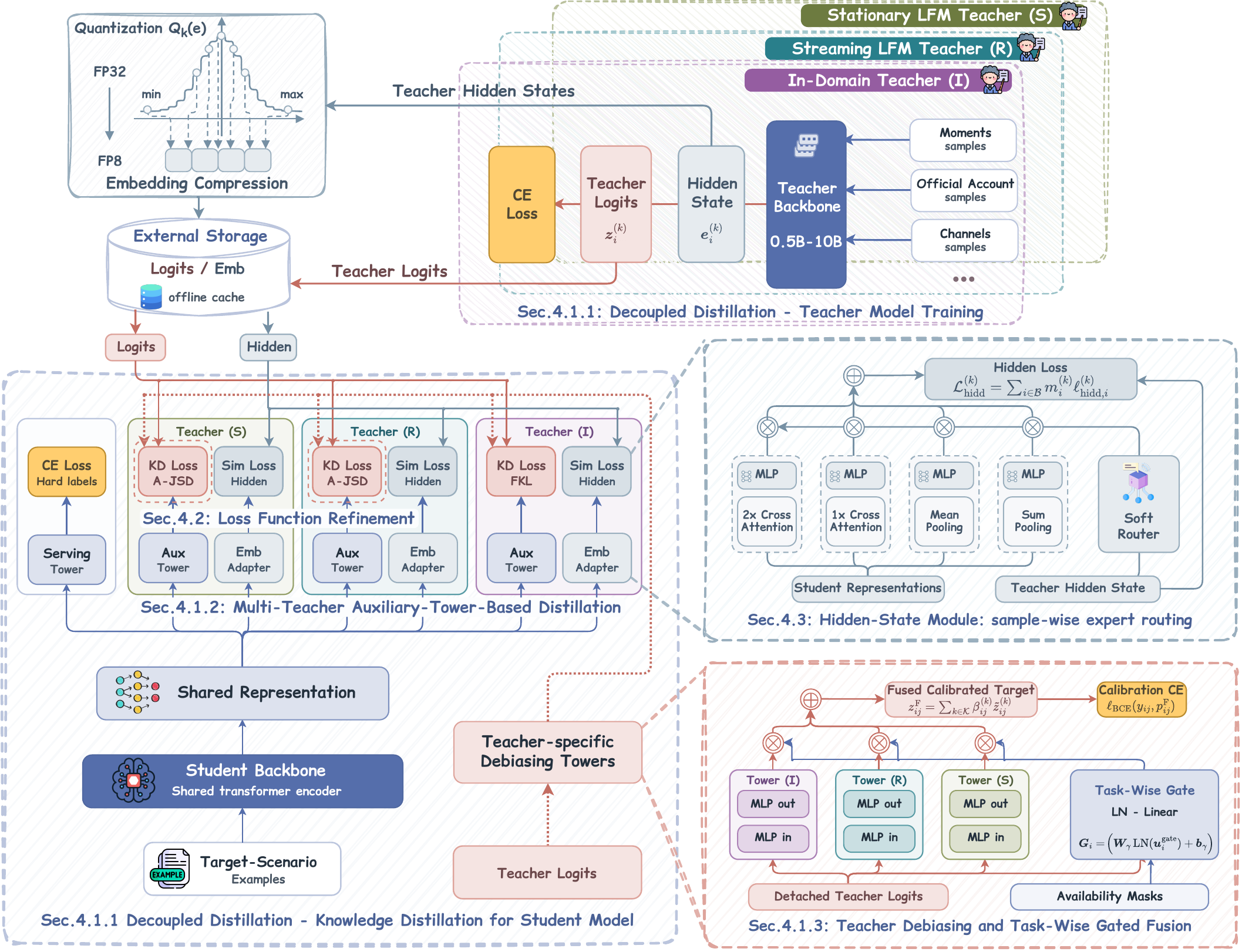}
    \caption{
    \textbf{AMScale-D distillation framework.} 
    Teacher logits and quantized hidden states are cached before student training (Section~\ref{sec:decoupled_distillation}). 
    On the shared student encoder, teacher-specific auxiliary towers learn from teacher predictions, while the serving tower learns from observed labels (Section~\ref{sec:auxiliary_tower_distill}). 
    Each auxiliary tower also receives a common target obtained by the teacher debiasing module  (Section~\ref{sec:teacher_debiasing}). 
    For logit distillation, the adaptive JSD is introduced for robust divergence measurement (Section~\ref{sec:distillation_loss}). 
    A separate, sample-wise router combines pooling and cross-attention experts to match each teacher’s hidden state for hidden state distillation (Section~\ref{sec:hidden_state_distillation}).
    }
    \label{fig:distillation_framework}
\end{figure}

Despite the potential of scaling model parameters, training data, and computational resources to enhance model capabilities, deploying large-scale models in online advertising recommendation systems remains challenging due to stringent latency and serving-efficiency requirements. 
In this case, knowledge distillation provides a promising approach to bridging this gap. 
Generally, it transfers knowledge from a powerful teacher model to a lightweight student model by using the teacher's outputs or internal representations as additional supervision during student training~\citep{gou2021knowledge,wang2021knowledge,ning2026multi}. 
In the previous section, we introduced three distinct model scaling strategies, resulting in three teacher models: \TT, \WT, and \DT. 
In this section, as shown in Figure~\ref{fig:distillation_framework}, we introduce the practical knowledge distillation solutions developed in \method for real-world industrial recommendation scenarios. 
Specifically, Section~\ref{sec:distillation_framework} presents the overall knowledge distillation architecture of \method. Section~\ref{sec:distillation_loss} elaborates on the proposed improvements to the distillation objectives. Section~\ref{sec:hidden_state_distillation} discusses the integration of hidden-state distillation to facilitate more efficient knowledge transfer.
Section~\ref{sec:objectives} presents the overall optimization objectives. 
Finally, Section~\ref{sec:effectiveness} conducts offline ablation experiments to evaluate the effectiveness of each proposed module.

\subsection{Auxiliary-Tower-Based Multi-Teacher Debiasing Distillation Framework}\label{sec:distillation_framework}
\noindent
In this subsection, we present the overall knowledge distillation architecture of \method, which consists of three main components: \textit{Decoupled Distillation Architecture}, \textit{Auxiliary-Tower-Based Distillation}, and \textit{Multi-Teacher Debiasing Distillation}. 

\subsubsection{Decoupled Distillation Architecture}\label{sec:decoupled_distillation}
Existing knowledge distillation methods can be broadly categorized into two paradigms: joint and decoupled distillation~\citep{recommendation2025external}. 
Under the joint distillation paradigm, teacher and student models are optimized concurrently, with the teacher dynamically generating supervision signals throughout student training. 
Despite its flexibility, this design introduces considerable computational overhead in industrial environments. 
Each student update requires corresponding teacher inference, tightly coupling the training processes of the two models. 
Consequently, training multiple students necessitates maintaining and querying multiple teachers, resulting in substantial resource consumption. 

\noindent
In contrast, as illustrated in the upper and lower parts of Figure~\ref{fig:distillation_framework}, we employ a decoupled distillation paradigm that separates teacher training from student training. 
Once the teacher has been fully trained, its supervision signals, including logits and hidden representations, are precomputed and persisted in an external high-throughput storage system. 
Student models can then independently retrieve these cached signals during training, eliminating the need for repeated teacher inference. 
This architecture enables a single teacher to serve multiple student training pipelines, significantly improving computational efficiency and development scalability.
Let $\mathcal{B}$ denote a mini-batch, and let $\boldsymbol{y}_i\in\{0,1\}^{L}$ and $m_{ij}\in\{0,1\}$ denote the task labels and the label-observation mask for sample $x_i$, respectively. 
Here, $L$ denotes number of binary pCVR prediction tasks, covering user actions such as activation, placing an order, submitting an appointment form, and adding a corporate WeChat customer service account. 
A value of $m_{ij}=0$ indicates that the label for the current sample is unavailable; otherwise, it is available.
We consider three teachers,
\begin{equation}
\mathcal{K}=\{\mathrm{I},\mathrm{R},\mathrm{S}\}.
\label{eq:teacher_set}
\end{equation}
For each $k\in\mathcal{K}$, the frozen teacher $T_{\bar\theta_k}$ produces logits $\boldsymbol{z}_i^{(k)}\in\mathbb{R}^{L}$ and a hidden representation $\boldsymbol{e}_i^{(k)}\in\mathbb{R}^{E_k}$. The offline cache is expressed as
\begin{align}
\mathcal{C}_k[x_i]
&=\bigl(\boldsymbol{z}_i^{(k)},\mathcal{Q}_k(\boldsymbol{e}_i^{(k)}),
        m_i^{(k)}\bigr),
\label{eq:teacher_cache}
\end{align}
where $\mathcal{Q}_k$ denotes the quantization operation used to reduce storage overhead, which will be introduced in Section~\ref{sec:hidden_state_distillation}. 
The sample mask $m_i^{(k)}\in\{0,1\}$ indicates whether the supervision signal from teacher $k$ is available for sample $x_i$. If the supervision signal is unavailable, the corresponding sample is excluded from distillation.
Student training retrieves these cached signals without updating $\bar\theta_k$.

\subsubsection{Multi-Teacher Auxiliary-Tower-Based Distillation}\label{sec:auxiliary_tower_distill}
Several knowledge distillation methods typically apply the supervision signals provided by the teacher directly to the student's main-task tower (i.e., serving towers in the recommendation model)~\citep{mansourian2025comprehensive,sun2025knowledge}. 
However, this practice may introduce substantial risks in industrial recommendation scenarios. 
For instance, cross-scenario training of \DT and asynchronous model updates of \WT may cause the teacher's predictions to deviate from the target distribution of the current serving scenario. 
Directly imposing distillation losses on the serving tower forces the final predictions to be jointly constrained by ground-truth labels and teacher-generated pseudo-labels. 
This couples task-specific learning with teacher imitation, increasing the risk of negative transfer and potentially compromising online recommendation performance, making this approach insufficiently robust for practical industrial deployments.

\noindent
To address this issue, we introduce an independent auxiliary distillation (AUX) tower for each teacher. 
As illustrated in the middle part of Figure~\ref{fig:distillation_framework}, by sharing the backbone, the student can acquire knowledge from the teacher, while the serving tower's dedicated parameters are supervised exclusively by ground-truth labels. 
This design allows potential teacher-specific prediction biases to be absorbed by the auxiliary towers, enabling effective knowledge transfer while minimizing their direct influence on the online student's final predictions. 

\paragraph{Teacher-Specific Auxiliary Towers.}
Let $\boldsymbol{H}_i=F_\theta(x_i)\in\mathbb{R}^{N\times d}$ denote the shared student token representation obtained after passing through multiple Transformer-based encoder layers, and let $\boldsymbol{h}_i\in\mathbb{R}^{d_h}$ denote the input to both the serving tower and the auxiliary towers, which is typically obtained by applying task-specific weighted fusion to the student token representations. 
We represent the serving tower by $S_\phi$ and the auxiliary tower associated with teacher $k$ by $A_{\psi_k}$:
\begin{equation}
\boldsymbol{q}_i^{\mathrm{srv}}=S_\phi(\boldsymbol{h}_i),
\qquad
\boldsymbol{q}_i^{(k)}=A_{\psi_k}(\boldsymbol{h}_i),
\qquad k\in\mathcal{K}.
\label{eq:student_probabilities}
\end{equation}
Each tower is abstracted as a two-layer MLP followed by an element-wise sigmoid, producing $L=32$ pCVR prediction probabilities. 
The serving parameters $\phi$ and teacher-specific auxiliary parameters $\{\psi_k\}_{k\in\mathcal{K}}$ are mutually disjoint, while the backbone is parameterized by $\theta$. 
Consequently, the logit-distillation objective $\mathcal{L}_{\mathrm{KD}}=\sum_{k\in\mathcal{K}}\mathcal{L}_{\mathrm{KD}}^{(k)}$ satisfies
\begin{equation}
\nabla_{\phi}\mathcal{L}_{\mathrm{KD}}=\boldsymbol{0},
\qquad
\nabla_{\theta}\mathcal{L}_{\mathrm{KD}}
=\sum_{k\in\mathcal{K}}\nabla_{\theta}\mathcal{L}_{\mathrm{KD}}^{(k)}.
\label{eq:aux_gradient_boundary}
\end{equation}
During training, the serving tower $S_\phi$ receives only hard-label supervision, whereas distillation updates the auxiliary towers $A_{\psi_k}$ and the shared backbone $F_\theta$. 
This separation removes direct distillation gradients from the serving-tower parameters without eliminating their indirect effects through the shared backbone.

\subsubsection{Teacher Debiasing Distillation}\label{sec:teacher_debiasing}
While multi-teacher auxiliary towers decouple teacher imitation from serving prediction at the architecture level, they cannot fully eliminate the impact of potentially biased teacher supervision. 
In particular, distributional discrepancies and update staleness in teacher signals may still propagate through the shared backbone and affect the student's representation learning. 
To further mitigate these issues, we introduce teacher debiasing modules to calibrate the supervision signals provided by individual teachers. 
Specifically, each module takes the corresponding teacher's outputs (e.g., logits) as input and is trained against ground-truth labels from the student's target scenario. 
This enables the debiasing tower to learn a task-specific adaptation mapping from teacher outputs to target scenario-aligned predictions. 
These calibrated predictions are subsequently used to supervise the corresponding auxiliary tower, improving the reliability of the teacher's distillation signals. 
Furthermore, with multiple teachers, each teacher generates its own calibrated logits.
Motivated by the ensemble learning paradigm~\citep{sagi2018ensemble,shen2019meal}, as illustrated in the lower-right part of Figure~\ref{fig:distillation_framework}, we propose a task-wise gated fusion mechanism to adaptively integrate the calibrated logits from different teachers. 
Specifically, it learns task-specific fusion weights to aggregate the predictions of multiple teachers, yielding more robust and accurate calibrated logits for supervising the auxiliary tower during distillation.

\paragraph{Teacher-Specific Debiasing Towers.}
For each teacher $k\in\mathcal{K}$, we use a separate debiasing tower (DT) to map its cached logits $\boldsymbol{z}_i^{(k)}$ to calibrated logits for the same $L$ tasks:
\begin{equation}
\widetilde{\boldsymbol{z}}_i^{(k)}
=\operatorname{MLP}_{\omega_k}\!\left(\operatorname{sg}(\boldsymbol{z}_i^{(k)})\right)
\in\mathbb{R}^{L}.
\label{eq:sa_logit_calibration}
\end{equation}
Each tower is a two-layer MLP with trainable parameters $\omega_k$. 
Throughout this section, $\operatorname{sg}(\cdot)$ denotes stop-gradient, which preserves its input in the forward pass and blocks gradients in the backward pass.

\paragraph{Task-Wise Gated Fusion.}
Each available teacher is calibrated across all $L$ tasks. We use a task-wise gate to combine their corrected logits, with the raw teacher logits and sample masks as its input:
\begin{align}
\boldsymbol{u}_i^{\mathrm{gate}}
&=[\boldsymbol{z}_i^{(\mathrm{I})};\boldsymbol{z}_i^{(\mathrm{R})};
   \boldsymbol{z}_i^{(\mathrm{S})};
   m_i^{(\mathrm{I})};m_i^{(\mathrm{R})};m_i^{(\mathrm{S})}]
   \in\mathbb{R}^{3(L+1)}, \nonumber\\
\boldsymbol{G}_i
&=\operatorname{reshape}_{3\times L}\!\left(
   \boldsymbol{W}_{\gamma}\operatorname{LN}(\boldsymbol{u}_i^{\mathrm{gate}})
   +\boldsymbol{b}_{\gamma}\right),
\label{eq:sa_gate_input}
\end{align}
where missing teacher inputs are zero-filled. For each task $j$, the gate normalizes scores over the available teachers:
\begin{equation}
\beta_{ij}^{(k)}=
\begin{cases}
\displaystyle\frac{m_i^{(k)}\exp(G_{i,kj})}
 {\sum_{a\in\mathcal{K}}m_i^{(a)}\exp(G_{i,aj})},
 & \sum_{a\in\mathcal{K}}m_i^{(a)}>0,\\[1ex]
0, & \text{otherwise}.
\end{cases}
\label{eq:sa_gate_weights}
\end{equation}
The resulting fused logits and probabilities are
\begin{equation}
z_{ij}^{\mathrm{F}}=\sum_{k\in\mathcal{K}}\beta_{ij}^{(k)}\widetilde z_{ij}^{(k)},
\qquad p_{ij}^{\mathrm{F}}=\sigma(z_{ij}^{\mathrm{F}}),
\label{eq:sa_fused_target}
\end{equation}
where $\sigma$ denotes the Sigmoid function. 
Samples without any available teacher are excluded from calibration and fused distillation. 
The DTs and gate are jointly supervised by hard-label supervision on $p_{ij}^{\mathrm{F}}$, while $\operatorname{sg}(p_{ij}^{\mathrm{F}})$ supervises each auxiliary tower. 
Thus, calibration does not update the frozen teachers or student backbone, and auxiliary distillation does not update the DTs or gate.

\subsection{Loss Function Refinement}\label{sec:distillation_loss}

Beyond architectural improvements, we further refine the distillation objective to accommodate variations in the reliability of supervision across individual samples. 
Given an input $x$, let $p$ and $q$ denote the positive-class prediction probabilities of the teacher and student, respectively, with the corresponding binary distributions defined as $P=(p,1-p)$ and $Q=(q,1-q)$. 
Conventional logit-level distillation aligns the teacher and student distributions using either the forward Kullback--Leibler (FKL) divergence~\citep{cui2024decoupled,zhang2023properties} or the reverse KL (RKL) divergence~\citep{li2026rethinking,song2026survey}, both of which have demonstrated effectiveness across various domains, including image classification~\citep{peng2019correlation,liu2021exploring}  and LLM on-policy distillation~\citep{agarwal2024policy,fu2026revisiting,song2026survey}:
\begin{align}
D_{\mathrm{FKL}} = D_{\mathrm{KL}}(P\|Q)
&= p \log \frac{p}{q} + (1-p) \log \frac{1-p}{1-q}, \nonumber\\
D_{\mathrm{RKL}} = D_{\mathrm{KL}}(Q\|P)
& =q \log \frac{q}{p} + (1-q) \log \frac{1-q}{1-p}.
\label{eq:FKL_RKL}
\end{align}

\begin{figure}[t]
    \centering
    \includegraphics[width=0.99\linewidth]{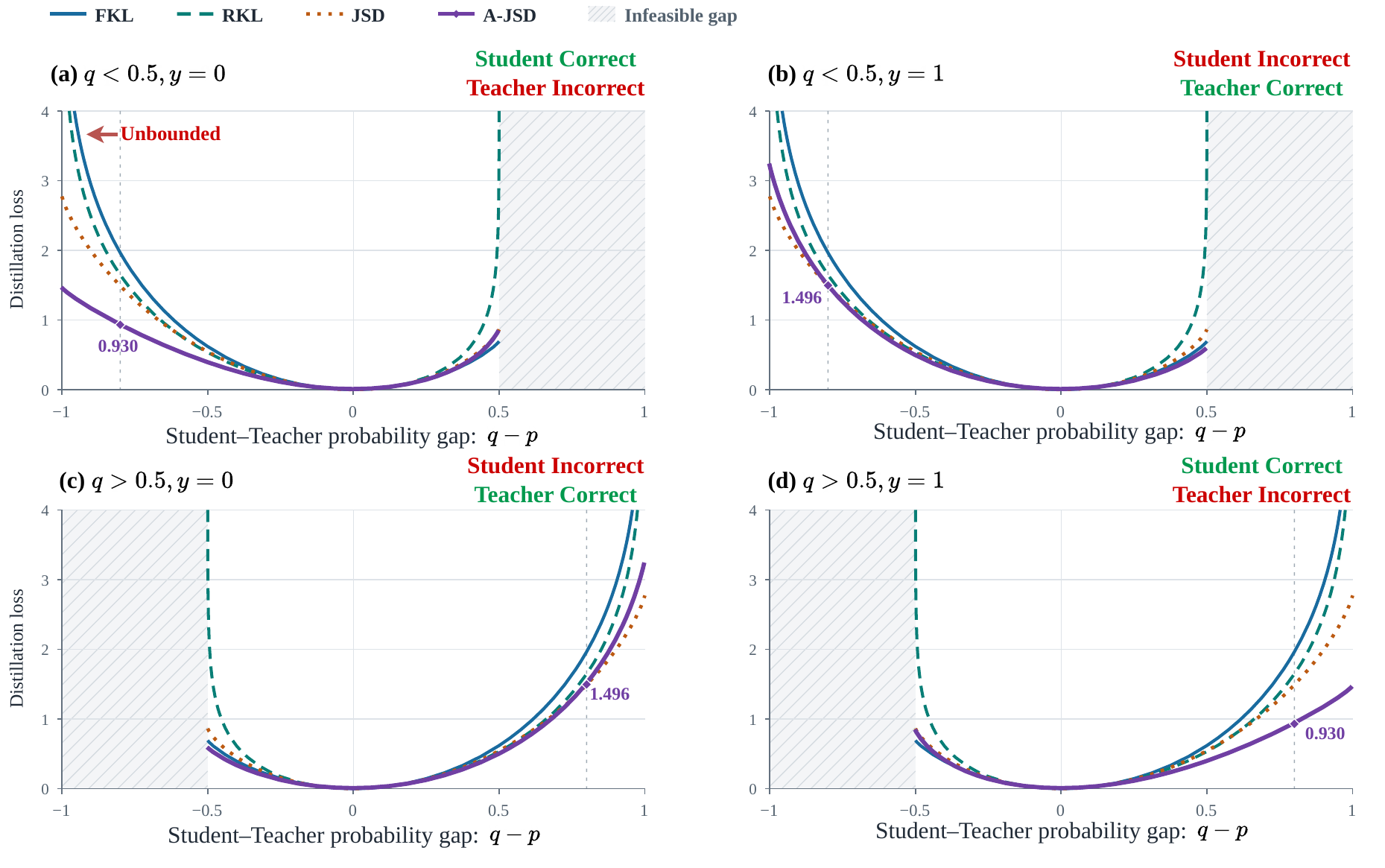}
    \caption{Illustration of the distillation losses versus signed student--teacher probability gap $q-p$. 
    For consistency in scale, the JSD loss is multiplied by a factor of 4.
    Within each row, the two figures use identical predictions but opposite ground-truth labels. 
    \textbf{Diamonds} mark A-JSD at $|q-p|=0.8$, and shading denotes infeasible probability gaps. 
}
    \label{fig:A_JSD}
\end{figure}

\noindent
Although these divergences share the same ideal alignment objective and attain their minimum when the teacher and student distributions are identical, both FKL and RKL are unbounded and asymmetric. 
When the teacher and student distributions substantially diverge, either divergence can grow arbitrarily large, potentially leading to unstable training. 
To address these limitations, the Jensen--Shannon divergence (JSD)~\citep{englesson2021generalized,ko2024distillm}, a symmetric and bounded measure of discrepancy between two probability distributions, is defined as:
\begin{equation}
D_{\mathrm{JSD}}(P,Q)
=\frac{1}{2}D_{\mathrm{KL}}(P\|M)
 +\frac{1}{2}D_{\mathrm{KL}}(Q\|M),
\qquad M=\frac{P+Q}{2},
\label{eq:JSD}
\end{equation}
which provides a smoother assessment of distributional discrepancies and thereby promotes more stable training. 
However, JSD captures only the distributional agreement between the teacher and student, without explicitly considering the reliability of the teacher's supervision signals in terms of their consistency with the ground-truth labels.
In industrial recommendation scenarios, the teacher's overall performance advantage does not necessarily imply that it outperforms the student on every sample. 
When the student's prediction is already closer to the observed label, an overly strong consistency constraint may conflict with the supervision from the ground truth. 
Therefore, building upon vanilla JSD, we further incorporate ground-truth labels as a sample-wise signal to adaptively regulate the strength of teacher imitation, resulting in an adaptive JSD (A-JSD) objective.
Specifically, A-JSD constructs a mixture distribution of the teacher and student and computes the JSD between the teacher / student distribution and this mixture:
\begin{align}
M_\alpha^{F}=\alpha P+(1-\alpha)Q,
\quad M_\alpha^R=\alpha Q+(1-\alpha)P, \nonumber\\
D_{\mathrm{A\text{-}JSD}}^{(\alpha)}(P,Q)
=\frac{1}{2}D_{\mathrm{KL}}(P\|M_\alpha^{F}) +\frac{1}{2}D_{\mathrm{KL}}(Q\|M_\alpha^{R}).
\label{eq:ajsd} 
\end{align}
To adaptively regulate the strength of teacher supervision, we use the difference between the absolute errors of the teacher and student with respect to the observed ground truth label $y\in\{0,1\}$:
\begin{align}
\Delta=&|y-p|-|y-q|
       =(2y-1)(q-p)\in[-1,1], \nonumber\\
&\alpha=\sigma\!\left(\log\frac{\alpha_0}{1-\alpha_0}
                     +\Delta\right),
\quad 0<\alpha_0<1.
\label{eq:adaptive_jsd_weight}
\end{align}
The coefficient $\alpha_0=0.1$ controls the baseline mixture~\citep{ko2024distillm}.
When the teacher incurs a larger prediction error than the student, $\alpha$ increases, shifting the mixture distribution closer to the teacher and thereby reducing the consistency penalty for that sample. 
Conversely, when the teacher's prediction is closer to the observed label, a smaller $\alpha$ preserves a larger alignment gap and imposes a stronger distillation constraint. 
In this way, vanilla JSD provides a bounded and smoothed measure of distributional discrepancy, while ground-truth feedback further regulates the alignment strength on a per-sample basis, thereby mitigating negative transfer caused by inconsistencies between teacher supervision and ground-truth labels.

\noindent
To explicitly illustrate how the four distillation objectives respond to disagreement between the teacher and student, Figure~\ref{fig:A_JSD} plots the distillation loss against the student–teacher probability gap $q-p$. 
As the teacher and student become increasingly confident in opposite classes, both FKL and RKL can grow without bound. 
Such samples can therefore contribute disproportionately to the distillation loss, potentially making training less stable. 
JSD remains bounded, but it assigns the same penalty to a given pair of predictions regardless of which prediction agrees with the observed label $y$. 
Consequently, it may encourage the student to imitate an incorrect teacher prediction even when the student itself is correct (Figure~\ref{fig:A_JSD} (a) and (d)). 
Consider the marked points at $q-p=-0.8$ in Figure~\ref{fig:A_JSD}~(a) and~(b), where the predictions are held fixed and only the label changes. 
When $y=0$, the student is correct and the teacher is incorrect; when $y=1$, the reverse holds. 
On the scale shown, JSD assigns a loss of $1.488$ in both cases, whereas A-JSD increases from $0.930$ to $1.496$. 
Thus, for the same teacher--student disagreement, A-JSD imposes a stronger imitation penalty when the observed label supports the teacher and a weaker one when it supports the student. 
This property makes A-JSD particularly suitable for scenarios with substantial discrepancies between teacher and student prediction distributions, such as distillation from \DT and \WT. 
In contrast, when the teacher provides relatively reliable predictions, as in the \TT setting, JSD / A-JSD usually achieves performance comparable to FKL.

\subsection{Hidden-State Distillation}\label{sec:hidden_state_distillation}

\noindent
Despite the improvement in the distillation loss, the current adaptive JSD-based approach still falls into the category of logit-level distillation, as it uses only the teacher's logits as supervision.
This imposes an inherent information bottleneck on knowledge transfer: the teacher's logits are scalar values, providing only limited information to the student~\citep{park2021learning,zagoruyko2016paying,kim2018paraphrasing}. 
This limitation is particularly pronounced in pCVR prediction, where the teacher produces only a single scalar corresponding to a binary prediction. 
To overcome this bottleneck, we further incorporate hidden-state distillation by extracting intermediate representations from the teacher and using them to provide additional supervision during online student training.

\noindent
In industrial applications, the enormous data volume imposes substantial storage overhead when directly retaining the teacher's intermediate hidden states. 
To mitigate this issue, we apply quantization techniques~\citep{gholami2022survey} to the high-dimensional teacher representations before storage, significantly reducing their storage footprint. 
During downstream student training, the quantized representations are first dequantized and used as supervision signals.
Mathematically, for teacher $k$, the reconstructed supervision is: 
\begin{equation}
\boldsymbol{t}_i^{(k)}
=\operatorname{sg}\!\left(\mathcal{R}_k\!\left(
  \mathcal{Q}_k(\boldsymbol{e}_i^{(k)})\right)\right),
\label{eq:hidden_cache_decode}
\end{equation}
where $\mathcal{Q}_k$ and $\mathcal{R}_k$ denote quantization and dequantization, respectively.

\noindent
Moreover, hidden state distillation typically relies on transformation modules to reconcile the dimensionality mismatch between teacher and student representations and establish cross-model representation alignment~\citep{kang2020rrd}. 
Nevertheless, the fitting capability of these modules is not necessarily indicative of the student's actual knowledge acquisition. 
Specifically, an under-expressive transformation module may impose an alignment bottleneck, hindering the extraction and mapping of relevant information already captured by the student. 
Conversely, an overly expressive transformation module may compensate for representation discrepancies through its own fitting capacity, allowing alignment errors to decrease without corresponding improvements in the student's representation quality.

\noindent
To accommodate the varying alignment requirements of different samples, we construct a heterogeneous expert pool comprising lightweight mapping modules and complex query decoders of varying depths. 
A sample-conditioned soft router dynamically aggregates the outputs of different experts, enabling adaptive representation alignment beyond the limitations of a single fixed transformation module.

\paragraph{Student Hidden-State Transformation.}
We instantiate a teacher-specific mixture-of-experts translator $\mathcal{T}_{\eta_k}$ for each $k\in\mathcal{K}$. Each translator reads the same unpooled student token representations $\boldsymbol{H}_i\in\mathbb{R}^{N\times d}$ and produces a representation in its teacher's $E_k$-dimensional space. Let $\overline{\boldsymbol{h}}_i=\frac{1}{N}\sum_{n=1}^{N}\boldsymbol{H}_{i,n}$. 
Here, we adopt four different experts:
\begin{align}
\boldsymbol{a}_{i,0}^{(k)}
&=\operatorname{MLP}_{k,0}(\overline{\boldsymbol{h}}_i), \quad
\boldsymbol{a}_{i,1}^{(k)}
=\operatorname{MLP}_{k,1}\!\left(\sum_{n=1}^{N}\boldsymbol{H}_{i,n}\right), \nonumber\\
\boldsymbol{a}_{i,2}^{(k)}
&=\operatorname{MLP}_{k,2}\!\left(\boldsymbol{q}_{i,2}^{(k,1)}
                                     +\overline{\boldsymbol{h}}_i\right), \quad
\boldsymbol{a}_{i,3}^{(k)}
=\operatorname{MLP}_{k,3}\!\left(\boldsymbol{q}_{i,3}^{(k,2)}
                                     +\overline{\boldsymbol{h}}_i\right),
\label{eq:hidden_experts}
\end{align}
where $\boldsymbol{q}_{i,r}^{(k,\ell)}\in\mathbb{R}^{d}$ denotes a learned-query representation after $\ell$ cross-attention decoder layers. 
The four output MLPs have independent parameters and map $d$ to $E_k$.
For query decoder-based expert $r\in\{2,3\}$, we initialize $\boldsymbol{q}_{i,r}^{(k,0)}$ with its own learned query, shared across samples. Each decoder layer performs
\begin{align}
\boldsymbol{u}_{i,r}^{(k,\ell)}
&=\boldsymbol{q}_{i,r}^{(k,\ell-1)}+
 \operatorname{MHA}_{k,r,\ell}\!\left(
  \operatorname{LN}(\boldsymbol{q}_{i,r}^{(k,\ell-1)}),
  \operatorname{LN}(\boldsymbol{H}_i),
  \operatorname{LN}(\boldsymbol{H}_i)\right), \nonumber\\
\boldsymbol{q}_{i,r}^{(k,\ell)}
&=\boldsymbol{u}_{i,r}^{(k,\ell)}+
 \operatorname{FFN}_{k,r,\ell}\!\left(
      \operatorname{LN}(\boldsymbol{u}_{i,r}^{(k,\ell)})\right),
\label{eq:hidden_query_decoder}
\end{align}
where MHA takes the normalized query as the query and the student tokens as both the keys and values.
For the FNN, we use the SwiGLU feed-forward block, denoted by
\begin{equation}
\operatorname{FFN}(\boldsymbol{u})
=\operatorname{Linear}_{\mathrm{out}}\!\left(
 \operatorname{Linear}_{\mathrm{v}}(\boldsymbol{u})\odot
 \operatorname{SiLU}(\operatorname{Linear}_{\mathrm{g}}(\boldsymbol{u}))\right).
\label{eq:hidden_swiglu}
\end{equation}
The query decoder-based experts use one and two decoder layers, respectively, and add the same mean-pooled student residual before their output MLPs. 
Subsequently, we introduce a soft router to adaptively determine the weights of different experts for each sample. 
The router is conditioned on the detached teacher representation, rather than on a student prediction:
\begin{align}
\boldsymbol{\rho}_i^{(k)}
&=\operatorname{Softmax}\!\left(
 \frac{\boldsymbol{W}_{k,2}^{\mathrm{r}}
  \operatorname{ReLU}(\boldsymbol{W}_{k,1}^{\mathrm{r}}
   \operatorname{LN}(\operatorname{sg}(\boldsymbol{t}_i^{(k)}))
   +\boldsymbol{b}_{k,1}^{\mathrm{r}})+\boldsymbol{b}_{k,2}^{\mathrm{r}}}{\tau_k}
 \right), \nonumber\\
\widehat{\boldsymbol{e}}_i^{(k)}
&=\mathcal{T}_{\eta_k}(\boldsymbol{H}_i;\boldsymbol{t}_i^{(k)})
 =\sum_{r=0}^{3}\rho_{i,r}^{(k)}\boldsymbol{a}_{i,r}^{(k)}
 \in\mathbb{R}^{E_k}.
\label{eq:hidden_moe_router}
\end{align}
Here, the Softmax is over the four experts, $\tau_k$ is the routing temperature. The final router MLP layer is zero-initialized, giving $\rho_{i,r}^{(k)}=1/4$ initially. 
Unlike the task-wise teacher gate in Equation~\eqref{eq:sa_gate_weights}, this router selects representation-transformation experts for each sample. 
It is used only during training, so conditioning it on teacher representations introduces no teacher dependency into serving.

\paragraph{Hidden-State Distillation Objective.}
After matching the dimensionality of the teacher and student hidden states, we measure their distributional discrepancy and incorporate it into the student's optimization objective. 
Specifically, we first apply independent normalization to the student and teacher representations: 
\begin{equation}
\boldsymbol{s}_i^{(k)}
=\operatorname{LN}(\widehat{\boldsymbol{e}}_i^{(k)}),
\qquad
\boldsymbol{t}_{i,\mathrm{n}}^{(k)}
=\operatorname{LN}(\operatorname{sg}(\boldsymbol{t}_i^{(k)})),
\label{eq:hidden_normalization}
\end{equation}
Subsequently, we adopt two complementary measures, namely Smooth L1 loss and cosine similarity ~\citep{ranzinger2024radio, chang2022distilhubert}, to capture the discrepancies between teacher and student hidden states from different perspectives:
\begin{align}
&\ell_{\mathrm{hidd},i}^{(k)}
=\gamma_{\mathrm{L1},k} \frac{1}{E_k}  \sum_{a=1}^{E_k}
 \operatorname{SL1}_1\!\left(s_{i,a}^{(k)}-t_{i,\mathrm{n},a}^{(k)}\right)
 +\gamma_{\mathrm{cos},k}\left(1-
 \operatorname{cos}_{\epsilon}(\boldsymbol{s}_i^{(k)},
                                      \boldsymbol{t}_{i,\mathrm{n}}^{(k)})\right),
\label{eq:hidden_sample_loss}\\
&\operatorname{SL1}_1(u)
=\begin{cases}\tfrac12u^2,& |u|<1,\\ |u|-\tfrac12,& |u|\geq1,\end{cases}
\quad
\operatorname{cos}_{\epsilon}(\boldsymbol{a},\boldsymbol{b})
=\frac{\boldsymbol{a}^{\top}\boldsymbol{b}}
 {\|\boldsymbol{a}\|_2 \cdot
  \|\boldsymbol{b}\|_2}.
\nonumber
\end{align}
Here, $\gamma_{\mathrm{L1},k}$ and $\gamma_{\mathrm{cos},k}$ are hyper-parameters to balance the impact of two terms.

\paragraph{In-Batch Contrastive Distillation.}
The Smooth L1 and cosine terms in Equation~\eqref{eq:hidden_sample_loss} align each student representation with the teacher representation of the same sample. 
However, such hidden-state distillation does not explicitly transfer the inter-sample relational knowledge encoded in teacher representations to the student. 
As a result, the student may learn overly similar representations across different samples, compromising their discriminative capability\red{~\cite{}}. 
To mitigate this issue, we incorporate an additional hidden state-based contrastive distillation objective, which pulls each student representation toward its corresponding teacher representation while pushing it away from the teacher representations of other samples in the current batch. 
This encourages the student to preserve the relative relationships among samples encoded by the teacher.
For teacher $k$, 
we use the layer-normalized student representations $\boldsymbol{s}_i^{(k)}$ and detached teacher representations $\boldsymbol{t}_{i,\mathrm{n}}^{(k)}$ from Equation~\eqref{eq:hidden_normalization}. With $\mathcal{N}(\boldsymbol{v})=\boldsymbol{v}/\max(\|\boldsymbol{v}\|_2,\epsilon)$ for numerical stability ($\epsilon>0$), the similarity between student anchor $i$ and teacher candidate $u$ is
\begin{equation}
 c_{iu}^{(k)}=\mathcal{N}(\boldsymbol{s}_i^{(k)})^{\top}
              \mathcal{N}(\boldsymbol{t}_{u,\mathrm{n}}^{(k)}),
 \qquad i,u\in\mathcal{B}.
 \label{eq:hidden_contrastive_similarity}
\end{equation}
The paired hidden state ($u=i$) is the positive, and the other valid hidden states ($u\ne i$) are in-batch negatives. 
With the temperature $\tau_{\mathrm{ctr}}$, the student-to-teacher contrastive loss is
\begin{equation}
 \mathcal{L}_{\mathrm{ctr}}^{(k)}
 =-\sum_{i\in\mathcal{B}}\log
 \frac{\exp(c_{ii}^{(k)}/\tau_{\mathrm{ctr}})}
      {\sum_{u\in\mathcal{B}}\exp(c_{iu}^{(k)}/\tau_{\mathrm{ctr}})}.
 \label{eq:hidden_contrastive_loss}
\end{equation}
Samples missing teacher $k$ serve as neither anchors nor candidates. If fewer than two valid samples are available, the contrastive term is zero.

\subsection{Overall Optimization.}\label{sec:objectives}

In this section, we present the detailed optimization objectives of \method, which can be broadly categorized into three components. 
(1) \textbf{Hard-label supervision}, which optimizes the serving head, teacher debiasing towers and their associated fusion gates using the cross-entropy loss; 
(2) \textbf{logit-level distillation}, which transfers knowledge to the auxiliary towers using both raw teacher logits and calibrated logits \(p_{ij}^{F}\) generated by the teacher debiasing modules; and 
(3) \textbf{hidden-state distillation}, which aligns intermediate teacher and student representations to facilitate the transfer of richer knowledge.

\paragraph{Hard-Label Supervision.}
First, ground-truth supervision is applied to the serving head to preserve its basic pCVR prediction capability. 
Meanwhile, the teacher debiasing modules are optimized using ground-truth labels to learn accurate calibration mappings that correct potential biases in teacher predictions.
Let $\ell_{\mathrm{BCE}}(y,q)=-y\log q-(1-y)\log(1-q)$. The objective of hard-label supervision is defined as:
\begin{align}
\mathcal{L}_{\mathrm{CE}}^{\mathrm{srv}}
&=\sum_{i\in\mathcal{B}}\sum_{j=1}^{L}
 m_{ij}\ell_{\mathrm{BCE}}(y_{ij},q_{ij}^{\mathrm{srv}}), \\
\mathcal{L}_{\mathrm{CE}}^{\mathrm{cal}}
&=\sum_{i\in\mathcal{B}}\sum_{j=1}^{L}
 m_{ij}\Bigl(\max_{a\in\mathcal{K}}m_i^{(a)}\Bigr)
 \ell_{\mathrm{BCE}}(y_{ij},p_{ij}^{\mathrm{F}}),
\label{eq:serving_calibration_ce}\\
\mathcal{L}_{\mathrm{CE}}
&=\mathcal{L}_{\mathrm{CE}}^{\mathrm{srv}}
  +\mathcal{L}_{\mathrm{CE}}^{\mathrm{cal}}.
\label{eq:combined_ce}
\end{align}
Here, the second term updates only the three DTs and their gate, using all observed task labels whenever at least one teacher is available. The factor $\max_{a\in\mathcal{K}}m_i^{(a)}$ excludes samples without teacher supervision.

\paragraph{Logit-Level Distillation Objectives.}
For logit-level distillation, in addition to using the raw logits from each teacher as supervision signals, we also incorporate the calibrated and fused logits from teacher debiasing module to supervise the auxiliary towers, thereby enabling more robust knowledge distillation.
Let $p_{ij}^{(k)}=\sigma(z_{ij}^{(k)})$ denote the raw prediction probability of teacher $k$. For brevity, $D_{\mathrm{KL}}(p\|q)$ and $D_{\mathrm{A\text{-}JSD}}^{(\alpha)}(p,q)$ denote the binary divergences defined before.

\noindent
Empirically, we observe relatively small discrepancies between the predictive distributions of the \TT and student, as both operate within the same scenario. 
In this setting, FKL is sufficient to accurately characterize their prediction mismatch, without requiring the additional adaptive treatment of A-JSD. 
We therefore retain FKL for the \TT and use A-JSD for the \DT and \WT:
\begin{equation}
\mathcal{D}_k(p,q;y)=
\begin{cases}
D_{\mathrm{FKL}}(p\|q), & k=\mathrm{I},\\
D_{\mathrm{A\text{-}JSD}}^{(\alpha)}(p,q), & k\in\{\mathrm{R},\mathrm{S}\},
\end{cases}
\label{eq:teacher_divergence_choice}
\end{equation}
where $\alpha$ is computed from $p$, $q$, and $y$ using Equation~\eqref{eq:adaptive_jsd_weight}. The raw-teacher and fused-target losses for auxiliary tower $k$ are
\begin{align}
\mathcal{L}_{\mathrm{raw}}^{(k)}
&=\sum_{i\in\mathcal{B}}\sum_{j=1}^{L}
 m_{ij}m_i^{(k)}
 \mathcal{D}_k\!\left(\operatorname{sg}(p_{ij}^{(k)}),q_{ij}^{(k)};y_{ij}\right), \\
\mathcal{L}_{\mathrm{fuse}}^{(k)}
&=\sum_{i\in\mathcal{B}}\sum_{j=1}^{L}
 m_{ij}\Bigl(\max_{a\in\mathcal{K}}m_i^{(a)}\Bigr)
 D_{\mathrm{FKL}}\!\left(\operatorname{sg}(p_{ij}^{\mathrm{F}})\|q_{ij}^{(k)}\right),
\label{eq:raw_fused_kd}\\
\mathcal{L}_{\mathrm{KD}}^{(k)}
&=\lambda_k\mathcal{L}_{\mathrm{raw}}^{(k)}
  +\mu_k\mathcal{L}_{\mathrm{fuse}}^{(k)},
\qquad \lambda_k,\mu_k\geq0.
\label{eq:per_teacher_logit_loss}
\end{align}
The raw term requires the corresponding teacher, whereas the fused term is available whenever at least one teacher provides supervision. Consequently, an auxiliary tower can still learn from the fused target when its own teacher is missing. 
Both terms supervise all observed tasks and are summed over valid samples; $\lambda_k$ and $\mu_k$ control their relative strengths. 
These values are chosen to ensure scale compatibility with hard-label supervision in Equation~\eqref{eq:combined_ce}.

\paragraph{Hidden State Distillation Objectives.}
For each teacher $k$, we combine the point-wise Smooth L1 and cosine loss in Equation~\eqref{eq:hidden_sample_loss} with the in-batch contrastive loss in Equation~\eqref{eq:hidden_contrastive_loss}:
\begin{equation}
\mathcal{L}_{\mathrm{hidd}}^{(k)}
=\sum_{i\in\mathcal{B}} \lambda_{\mathrm{hidd}}\ell_{\mathrm{hidd},i}^{(k)}
 +\lambda_{\mathrm{ctr}}\mathcal{L}_{\mathrm{ctr}}^{(k)},
\qquad k\in\mathcal{K}.
\label{eq:three_hidden_losses}
\end{equation}
Both terms are summed over valid student anchors in $\mathcal{B}$. The coefficients $\lambda_{\mathrm{hidd}}$ and $\lambda_{\mathrm{ctr}}$ denote the relative weight of the hidden state distillation term and the contrastive term.

\paragraph{Overall Objectives.}
Combining hard-label learning, logit-level distillation, and hidden-state alignment, we minimize the following objective over the trainable parameters $\Theta=\{\theta,\phi,\gamma,\{\psi_k,\omega_k,\eta_k\}_{k\in\mathcal{K}}\}$:
\begin{align}
\mathcal{L}_{\mathrm{total}}
&=\mathcal{L}_{\mathrm{CE}}+
 \sum_{k\in\mathcal{K}}\left(
   \mathcal{L}_{\mathrm{KD}}^{(k)}+\mathcal{L}_{\mathrm{hidd}}^{(k)}\right)
\label{eq:total_distillation_objective}
\end{align}

\subsection{Effectiveness Analysis}\label{sec:effectiveness}
We conduct extensive experiments and analyses to answer the following research questions (\textbf{RQ}):
\begin{itemize}[leftmargin=*]
    \item \textbf{RQ1:} Can incorporating multiple teachers enhance the capabilities of the online-serving student?
    \item \textbf{RQ2:} Does the teacher debiasing module provide more accurate supervision signals?
    \item \textbf{RQ3:} Does the proposed A-JSD outperform conventional divergence measures?
    \item \textbf{RQ4:} Can hidden-state distillation facilitate additional knowledge transfer?
\end{itemize}

\paragraph{Experimental Setting.}
To reduce training cost, we conduct ablations for the distillation methods for pCVR prediction on WeChat Moments using one month of training data. The student has 127M dense parameters, compared with our latest teachers 4B for the \TT, 2B for the \DT, and 1.2B for the \WT.
We use day-level AUC as the metric, computing AUC separately for each evaluation day. 
It is worth noting that, since the models are trained using only one month of data, the performance differences among the compared variants are relatively small (approximately 0.001–0.1 pp). Nevertheless, our practical experience suggests that differences of this magnitude are sufficient to reveal meaningful performance gaps between methods.
Table~\ref{tab:distillation_ablation} reports lift over a student trained without distillation for four conversion tasks: \textbf{Activation}, \textbf{Order},  \textbf{Form}, and \textbf{Contact} as mentioned in Section~\ref{sec:preliminaries}. 
Higher values are better. 
To address the aforementioned research questions, we design the following experiments.
To ensure a fair comparison and allow each variant to achieve its best performance, we apply variant-specific adjustments where necessary. 
For example, we multiply the JSD-based logit distillation loss in Equation~\eqref{eq:raw_fused_kd} by an additional scaling factor to ensure consistency in loss magnitude.
\begin{itemize}[leftmargin=*]
    \item \textbf{Experimental IDs: T1–T5.} Based on the architecture introduced in Section~\ref{sec:auxiliary_tower_distill}, we first investigate the benefits of multi-teacher distillation by varying the number of teachers involved in the distillation process. (\textbf{RQ1})
    \item \textbf{Experimental ID: L1.} Building upon the multi-teacher distillation framework, we then evaluate the effectiveness of the teacher debiasing modules introduced in Section~\ref{sec:teacher_debiasing}. (\textbf{RQ2})
    \item \textbf{Experimental IDs: L2–L4.} Next, based on the multi-teacher distillation framework equipped with teacher debiasing modules, we compare the performance of different divergence measures to demonstrate the effectiveness of A-JSD presented in Section~\ref{sec:distillation_loss}. (\textbf{RQ3})
    \item \textbf{Experimental IDs: H1–H3.} Finally, we evaluate the effectiveness of hidden-state distillation introduced in Section~\ref{sec:hidden_state_distillation}, followed by an investigation of the proposed Teacher-specific mixture-of-experts translator and contrastive distillation loss (CL). (\textbf{RQ4})
\end{itemize}

\begin{table*}[t]
\centering
\caption{Offline distillation ablations on WeChat Moments with one month training data. Each entry is the AUC lift (pp) over the undistilled student. Bold denotes the best result in each column. 
}
\label{tab:distillation_ablation}
\begingroup
\small
\setlength{\tabcolsep}{3.5pt}
\renewcommand{\arraystretch}{1.12}
\resizebox{0.9\linewidth}{!}{%
\begin{tabular}{@{}l|lccccc|r|r|r|r|r@{}}
\hline
& & \multicolumn{5}{c}{\textbf{Distillation configuration}} & \multicolumn{5}{c}{\textbf{AUC lift $\uparrow$}} \\
\cline{2-6}\cline{7-12}
{\textbf{RQ}} & {\textbf{ID}} & {\textbf{Teachers}} & {\textbf{Logit loss}} & {\textbf{DT}} & {\textbf{Translator}} & {\textbf{CL}} & \textbf{Activation} & \textbf{Order} & \textbf{Form} & \textbf{Contact} & \textbf{Overall} \\
\hline
 & B0 & \multicolumn{4}{l}{Undistilled Student (reference)} & & -- & -- & -- & -- & -- \\
\hline
\rowcolor{gray!15}\multicolumn{12}{@{}l}{\emph{Teacher sources: auxiliary-tower distillation with FKL}} \\
\textbf{RQ1} & T1 & $\mathrm{I}$       & FKL & -- & -- & -- & 0.2392 & 0.3389 & 0.2788 & 0.1347 & 0.2479 \\
\textbf{RQ1} & T2 & $\mathrm{R}$       & FKL & -- & -- & -- & 0.1765 & 0.3077 & 0.2562 & 0.1255 & 0.2165 \\
\textbf{RQ1} & T3 & $\mathrm{S}$       & FKL & -- & -- & -- & 0.0700 & 0.1986 & 0.1221 & 0.0481 & 0.1097 \\
\textbf{RQ1} & T4 & $\mathrm{R,S}$     & FKL & -- & -- & -- & 0.1873 & 0.3449 & 0.2795 & 0.1300 & 0.2354 \\
\textbf{RQ1} & T5 & $\mathrm{I,R,S}$   & FKL & -- & -- & -- & 0.2382 & 0.3910 & 0.3310 & 0.1587 & 0.2797 \\
\hline
\rowcolor{gray!15}\multicolumn{12}{@{}l}{\emph{Teacher debiasing and choice of logit objective}} \\
\textbf{RQ2} & L1 & $\mathrm{I,R,S}$ & FKL   & \ding{51} & -- & -- & 0.2414 & 0.4003 & 0.3463 & 0.1609 & 0.2872 \\
\textbf{RQ3} & L2 & $\mathrm{I,R,S}$ & RKL   & \ding{51} & -- & -- & 0.2259 & 0.3884 & 0.3319 & 0.1526 & 0.2747 \\
\textbf{RQ3} & L3 & $\mathrm{I,R,S}$ & JSD   & \ding{51} & -- & -- & 0.2473 & 0.4275 & 0.3715 & 0.1693 & 0.3039 \\
\textbf{RQ3} & L4 & $\mathrm{I,R,S}$ & A-JSD & \ding{51} & -- & -- & 0.2506 & 0.4280 & 0.3751 & 0.1697 & 0.3058 \\
\hline
\rowcolor{gray!15}\multicolumn{12}{@{}l}{\emph{Hidden-state supervision on top of L4}} \\
\textbf{RQ4} & H1 & $\mathrm{I,R,S}$ & A-JSD & \ding{51} & Mean--MLP & -- & 0.2555 & 0.4516 & 0.4086 & 0.1724 & 0.3220 \\
\textbf{RQ4} & H2 & $\mathrm{I,R,S}$ & A-JSD & \ding{51} & MoE & -- & 0.2567 & 0.4801 & 0.4275 & 0.1817 & 0.3365 \\
\textbf{RQ4} & H3 & $\mathrm{I,R,S}$ & A-JSD & \ding{51} & MoE & \ding{51} & \textbf{0.2639} & \textbf{0.4851} & \textbf{0.4285} & \textbf{0.1840} & \textbf{0.3404} \\
\hline
\end{tabular}}
\par\smallskip
\begin{minipage}{\linewidth}\footnotesize\raggedright
All distilled variants use teacher-specific auxiliary towers. $\mathrm{I}$, $\mathrm{R}$, and $\mathrm{S}$ denote the \TT, \DT, and \WT, respectively. DT denotes teacher debiasing towers; CL denotes the in-batch contrastive loss. Mean--MLP uses mean pooling followed by a single MLP; MoE uses the teacher-specific mixture-of-experts translator with a learned router. A-JSD denotes the adaptive JSD in Equation~\eqref{eq:teacher_divergence_choice}. 
\end{minipage}
\endgroup
\end{table*}

\paragraph{Ablation Results.}
Based on the results in Table~\ref{tab:distillation_ablation}, we can draw the following observations:

\noindent
\textbf{(1) Multiple teachers provide complementary supervision signals from different perspectives, collectively improving the performance of the online-serving student model (RQ1).} 
With FKL and no teacher debiasing or hidden-state supervision, each teacher individually yields positive lift on every task (T1--T3 versus B0). 
The \TT gives the largest overall lift ($0.2479$\,pp), followed by the other two teachers ($0.2165$\,pp and $0.1097$\,pp). 
Thus, teacher supervision can benefit the student through a training-only auxiliary tower while the serving head remains supervised by observed labels. 
Without teacher debiasing tower or hidden-state distillation, combining all three teachers raises overall lift to $0.2797$\,pp (T5), compared with $0.2479$\,pp for the strongest single teacher (T1) and $0.2354$\,pp for the two-teacher combination (T4). 
This result provides clear evidence that different teachers offer distinct supervision signals and transfer complementary knowledge to the online-serving model, validating the effectiveness of incorporating multiple teachers with different scaling strategies.

\noindent
\textbf{(2) The teacher debiasing module improves the quality of supervision provided to the online-serving student by mitigating potentially harmful knowledge transfer arising from potential teacher biases (RQ2).} 
With the three teachers and FKL held fixed, enabling the debiasing module increases the overall AUC lift from $0.2797$\,pp to $0.2872$\,pp (T5 versus L1). Improvements are observed across all four tasks, with the largest gain achieved on the Form task, where the AUC lift increases from $0.3310$\,pp to $0.3463$\,pp. 
This suggests that calibrating teacher predictions with target-scenario labels leads to more reliable supervision and more effective knowledge transfer.

\noindent
\textbf{(3) A-JSD explicitly accounts for the discrepancies between teacher and student predictions relative to the ground-truth labels, enabling more stable and appropriate measurement of their distributional discrepancy (RQ3). } 
With the teacher set and teacher debiasing configuration unchanged, A-JSD achieves the highest overall AUC lift of $0.3058$\,pp, compared with $0.3039$\,pp for JSD, $0.2872$\,pp for FKL, and $0.2747$\,pp for RKL (L1–L4).
Additionally, comparing L3 and L4 shows that incorporating observed labels to regulate teacher imitation further improves the overall AUC lift by $0.0019$\,pp. 
The improvement is positive across all four tasks, with the largest gain on Form ($+0.0036$\,pp). 
These results demonstrate the effectiveness of A-JSD over FKL, RKL, and conventional JSD, particularly when teacher supervision signals may contain noise.

\noindent
\textbf{(4) By transferring intermediate representations from teachers, hidden-state distillation provides the student with richer supervision signals and achieves larger performance gains than conventional logits-based distillation (RQ4). }
Adding hidden-state supervision through a mean-pooling MLP increases the overall lift from $0.3058$\,pp to $0.3220$\,pp (L4 vs. H1), indicating that hidden-state distillation enables more effective knowledge transfer from the teacher to the student. 
Replacing that mapping with the teacher-specific MoE translator, while keeping the loss in Equation~\eqref{eq:hidden_sample_loss} unchanged and the contrastive loss (CL) disabled, brings overall lift to $0.3365$\,pp (H2). 
This separates the $0.0162$\,pp gain from introducing hidden-state supervision from the further $0.0145$\,pp gained by changing the hidden-state translator. 
This observation underscores the critical role of effective hidden-state alignment translators in maximizing the benefits of hidden-state distillation. 
With the MoE translator fixed, enabling CL increases overall lift from $0.3365$\,pp to $0.3404$\,pp (H2 versus H3). Activation shows the largest increment ($+0.0072$\,pp), followed by Order ($+0.0050$\,pp). 
The full configuration achieves the highest reported lift on all four tasks, indicating that distinguishing the paired teacher hidden state from other in-batch targets adds a useful signal beyond matching the paired representation alone.

\section{Online Experiments}
\label{sec:online_experiment}

\subsection{Experimental Setup}
\label{sec:online_setup}

We conduct online A/B tests in all Tencent Ads pCVR scenarios: WeChat Moments, WeChat Channels, WeChat Official Accounts, Alliance and PCAD.
Each scenario has its own \TT. The \DT and the \WT serve as two additional teachers shared across all five scenarios, bringing the total to seven offline teachers.
Distillation signals, including logits and quantized hidden states, are stored in Apache Iceberg tables for pre-training and in a high-throughput key-value (KV) cache for online incremental training.
Distillation incurs additional costs only for pre-training and storage; the online inference pipeline and its serving cost remain unchanged.

\noindent
\textbf{Evaluation Metrics.}
We mainly measure AUC and the distillation transfer rate (TR) in offline experiments, and GMV in online A/B tests.
The student is distilled from three teachers, $\mathcal{K}=\{I,R,S\}$.
We define TR as
\begin{equation}
\mathrm{TR}
= \frac{A_{\mathrm{distilled}} - A_{\mathrm{base}}}
       {A_{\mathrm{ref}} - A_{\mathrm{base}}}
\times 100\%,
\label{eq:distillation_transfer_rate}
\end{equation}
where $A_{\mathrm{distilled}}$ and $A_{\mathrm{base}}$ denote the AUCs
of the distilled student and the student trained without distillation, respectively. 
The reference AUC $A_{\mathrm{ref}}=\max_{k\in\mathcal{K}} A_k$, where $A_k$ is the AUC of each teacher $k$.

\subsection{Comparison of Distillation Transfer Rates}
\label{sec:transfer_rate}
\begin{figure}[t]
\centering
\includegraphics[width=\linewidth]{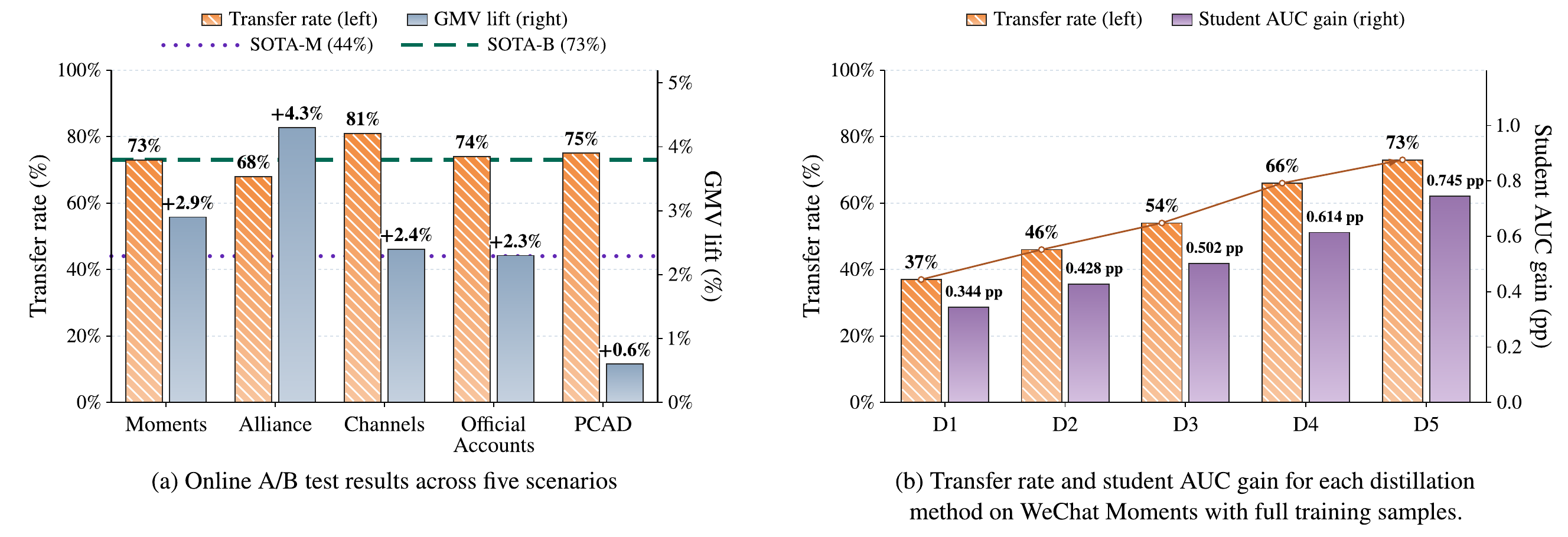}
\caption{(a) Online A/B test results across five scenarios: transfer rate (orange bars, left axis) and GMV lift (blue-gray bars, right axis). The purple dashed line and the dark green dashed line indicate the transfer rates reported by Meta Ads~\citep{liu2026solaris} (SOTA-M) and ByteDance Ads~\citep{ding2026rec} (SOTA-B) , respectively.
(b) Distillation ablations in the full training window: transfer rate (orange bars, left axis) and student AUC gain (purple bars, right axis). The brown line connects the tops of the transfer-rate bars. 
The configuration of each experimental ID in (b) is summarised in Table~\ref{tab:distillation_configs}.
}
\label{fig:transfer_rate_gmv}
\end{figure}

To thoroughly evaluate the proposed distillation methods, we construct five progressively enhanced variants (D1--D5) guided by the ablation results in Section~\ref{sec:distillation}, which incrementally introduce teacher debiasing, distillation loss refinement, hidden-state distillation, and finally the \TT{}.
All variants are trained on the same training data as the online-serving downstream model and are compared with its undistilled counterpart on the WeChat Moments pCVR task. The results are shown in Figure~\ref{fig:transfer_rate_gmv}(b).


\noindent
\textbf{Auxiliary Distillation and Teacher Debiasing (D1$\rightarrow$D2).}
As shown in Figure~\ref{fig:transfer_rate_gmv}(b), auxiliary distillation (AUX) with the FKL loss using only the Streaming LFM Teacher (D1: AUX+FKL with R) achieves a student AUC gain of $0.344$\,pp over the baseline, with a transfer rate of $37\%$.
Adding the \WT together with debiasing towers (D2: AUX+FKL+DT with (R,S)) increases the student AUC gain to $0.428$\,pp and the transfer rate to $46\%$.
The additional $0.084$\,pp in AUC gain and $9$ percentage points in transfer rate reflect the combined effect of the additional teacher and debiasing.

\noindent
\textbf{Optimization of the Distillation Loss (D2$\rightarrow$D3).}
With the auxiliary towers and teacher debiasing held fixed, the introduction of JSD (D3: AUX+DT+JSD with (R,S)) yields an AUC gain of $+0.074$\,pp and an additional increase of $8$ percentages in the transfer rate to $54\%$. Under this setting, JSD achieves more effective cross-scenario knowledge transfer. Similar ablation conclusions are further corroborated in Table~\ref{tab:distillation_ablation}.

\begin{table}[t]
\centering
\caption{Distillation configurations of different experiments in Figure~\ref{fig:transfer_rate_gmv}(b).}
\label{tab:distillation_configs}
\small
\setlength{\tabcolsep}{3.5pt}
\begin{tabular}{@{}
>{\centering\arraybackslash}p{1.25cm}|
>{\centering\arraybackslash}p{2.0cm}
>{\centering\arraybackslash}p{1.2cm}
>{\centering\arraybackslash}p{2.0cm}
>{\centering\arraybackslash}p{1.5cm}
>{\centering\arraybackslash}p{2.0cm}
>{\centering\arraybackslash}p{1.5cm}
@{}}
\toprule
\cmidrule(lr){2-7}
\textbf{ID} & \textbf{Teachers} & \textbf{Arch.} & \textbf{Logit loss} &
\textbf{DT} & \textbf{Hiddenstate Translator} & \textbf{CL} \\
\midrule
D1 & $\mathrm{R}$     & AUX & FKL   & --        & --        & -- \\
D2 & $\mathrm{R,S}$   & AUX & FKL   & \ding{51} & --        & -- \\
D3 & $\mathrm{R,S}$   & AUX & JSD   & \ding{51} & --        & -- \\
D4 & $\mathrm{R,S}$   & AUX & JSD   & \ding{51} & Mean--MLP & -- \\
D5 & $\mathrm{I,R,S}$ & AUX & A-JSD & \ding{51} & MoE       & \ding{51} \\
\bottomrule
\end{tabular}

\vspace{3pt}
\begin{minipage}{0.95\linewidth}
\footnotesize
Teachers: I = \TT, R = \DT, S = \WT. See Table~\ref{tab:distillation_ablation} for the definitions of other notations.
\end{minipage}
\end{table}

\noindent
\textbf{Joint Hidden-State Supervision(D3$\rightarrow$D5).}
Building on D3, adding hidden-state distillation (D4: AUX+DT+JSD+HS-MeanMLP with (R,S)) increases the student AUC gain from $+0.502$\,pp to $+0.614$\,pp and the transfer rate from $54\%$ to $66\%$, an increase of $12$ percentages. Moreover, with the further introduction of \TT, A-JSD, MoE Hiddenstate translator and the contractive loss(D5: AUX+DT+A-JSD+HS-MoE+CL with (I,R,S)), the AUC gain reaches $+0.745$\,pp, and the transfer rate increases by $7\%$ to $73\%$.

\noindent
\textbf{Comparison with Industry Practice.}
We further compare our results with transfer rates reported in industry as shown in Figure~\ref{fig:transfer_rate_gmv}(a). 
Meta Ads reports a transfer rate of 44\%~\citep{liu2026solaris}, which is lower than that achieved by our method in most scenarios. 
In contrast, ByteDance Ads reports a transfer rate of 73\%~\citep{ding2026rec}, which is comparable to ours in some scenarios, such as WeChat Moments.

In other scenarios, our transfer rate can be even higher; on Channels, for example, it reaches $81\%$. These numbers come from different platforms, data, and model architectures, so the comparison serves as a reference for the level of transfer efficiency rather than a controlled head-to-head evaluation.

\subsection{Online A/B Test Results}
\label{sec:online_abtest}
We extend this distillation paradigm, in which the \TT, the \DT, and the \WT jointly supervise the downstream student models with billion-scale dense parameters, to all pCVR scenarios in Tencent Ads. All online experiments are conducted as user-level A/B tests on $20\%$ of the traffic, where the treatment and control groups are compared on main business metric GMV. The online results are shown in Figure~\ref{fig:transfer_rate_gmv}(a). All five scenarios obtain positive GMV gains, namely $+2.9\%$ on Moments, $+2.4\%$ on Channels, $+2.3\%$ on Official Accounts(with Miniprograms), $+4.3\%$ on Alliance and $+0.6\%$ on PCAD, ranging from $+0.6\%$ to $+4.3\%$. 
These results indicate that the effectiveness of the multi-teacher joint distillation strategy not only works in the Moments scenario, but also achieves stable positive gains in other scenarios.

\section{Related Work}\label{sec:related_work}
This section reviews recent industrial work on model scaling and knowledge distillation for recommendation. 
These systems address a common problem: a larger model can learn from more data and longer user histories, but it may be too expensive to run for every ranking request. 
The approaches below differ in what they transfer from the large model and how the serving model uses it.

\noindent
\textbf{ExFM}~\citep{recommendation2025external} trains one large foundation model on data from several advertising domains. 
It logs the teacher's predictions so that multiple smaller ranking models can train on them independently. 
Each student has two heads on a shared backbone: the serving head learns from observed labels, while an auxiliary head learns from the teacher's soft labels. 
This separation limits the effect of cross-domain teacher bias on the serving head. 
To account for stale predictions, ExFM also trains a Student Adapter on recent labels. 
The adapter corrects the teacher's scores before the distillation head uses them as targets.

\noindent
\textbf{LoopFM}~\citep{zheng2026loopfm} addresses a limitation of logit-based distillation: a single score says little about what the teacher learned from an interaction. 
LoopFM extracts activations from selected teacher layers, compresses them with an autoencoder, and groups past interactions into a time-ordered sequence for each user. 
The serving model reads this sequence alongside its own features. 
It does not need to run the teacher on the current request, but it does use the stored teacher embeddings at inference. 
These embeddings are therefore inputs, not hidden-state targets that the student must reproduce. 
\textbf{SOLARIS}~\citep{liu2026solaris} adopts a design similar to that of LoopFM, and thus we omit further discussion here.

\noindent
\textbf{Rec-Distill}~\citep{ding2026rec} scales teachers to as many as 24 billion dense parameters and models behavior histories of up to 20,000 events. 
It records teacher predictions during the forward pass and reuses them for batch and streaming student training. 
The student shares a backbone between two towers. 
The main serving tower is trained exclusively on ground-truth labels, whereas the auxiliary tower is trained with both the task loss and the distillation loss. 
When teacher and student data are sampled at different rates, Rec-Distill applies the student's sampling correction to both logits before matching their probabilities.

\noindent
\textbf{Relation to \method.}
As shown in Table~\ref{tab:industrial_kd_comparison}, we categorize the differences between our work and recent studies into three aspects: teacher sources (\textbf{Sources}), logit-level distillation (\textbf{Logit}), and representation-level distillation (\textbf{Representation}). 
The first concerns the number of teacher supervision sources. 
The second covers logit-level design choices, including auxiliary-tower distillation, teacher debiasing, and divergence measurement. 
The third focuses on the use of intermediate hidden states and the incorporation of contrastive loss. A detailed comparison is provided below.

\noindent
ExFM, LoopFM, and Rec-Distill each use one teacher per student. 
In contrast, \method combines three sources of supervision: the \TT captures patterns within the target scenario, the \DT learns knowledge from extensive cross-scenario data, and the \WT learns from shuffled historical data to better capture users' long-term preferences.
By exploiting the distinct yet complementary strengths of these teachers, \method provides the student with more diverse and comprehensive supervision, leading to improved recommendation performance.

\noindent
While auxiliary towers and teacher debiasing modules have been explored in many recent studies, existing approaches predominantly consider single-teacher scenarios. 
In contrast, \method introduces a dedicated architecture that handles knowledge transfer and teacher calibration from multiple teachers. 
Specifically, we assign an independent distillation tower to each teacher, enabling their distinct knowledge to be effectively integrated into the student. 
For teacher debiasing, we introduce independent debiasing towers and further employ a task-wise gated fusion strategy to aggregate the logits produced by multiple teachers. This produces more robust calibrated logits, which are subsequently used as supervision signals for distillation. 

\noindent
Beyond the differences in the number and architecture of teachers, \method also improves how distribution discrepancies are measured. 
Most existing methods (e.g., ExFM, LoopFM, Rec-Distill) rely on forward Kullback–Leibler (FKL) divergence to measure the discrepancy between teacher and student distributions. 
In contrast, \method adopts Jensen–Shannon divergence (JSD) and additionally accounts for the consistency between teacher supervision and ground-truth labels, resulting in a more stable and robust distillation objective.

\noindent
In contrast to purely logit-based distillation methods (ExFM and Rec-Distill) and methods that directly feed teacher hidden states into the student as input features (LoopFM and SOLARIS), \method enables more comprehensive representation-level knowledge transfer. 
Specifically, it develops a teacher-specific mixture-of-experts translator that adaptively aligns the representation dimensions of the student and different teachers. 
Multiple complementary objectives, such as Smooth L1 loss and cosine similarity, are then employed to capture different aspects of teacher–student representation discrepancies, allowing the student to learn richer knowledge from the teachers. 
Moreover, \method introduces contrastive distillation to explicitly preserve the inter-sample relationships encoded in teacher representations. 
These designs extend beyond the distillation architectures considered in existing industrial approaches.

\begin{table}[htbp]
\centering
\caption{How industrial RecSys transfer knowledge from large teachers to serving models. 
}
\label{tab:industrial_kd_comparison}
\begingroup
\small
\setlength{\tabcolsep}{5pt}
\renewcommand{\arraystretch}{1.12}
\begin{tabularx}{\linewidth}{@{}
    >{\hsize=0.9\hsize\linewidth=\hsize\raggedright\arraybackslash}X
    >{\hsize=1.3\hsize\linewidth=\hsize\raggedright\arraybackslash}X|
    >{\hsize=0.5\hsize\linewidth=\hsize\centering\arraybackslash}X
    >{\hsize=0.90\hsize\linewidth=\hsize\centering\arraybackslash}X
    >{\hsize=0.90\hsize\linewidth=\hsize\centering\arraybackslash}X
    >{\hsize=1.0\hsize\linewidth=\hsize\centering\arraybackslash}X
@{}}
\toprule
\multirow{2}{*}{\textbf{Category}} & \multirow{2}{*}{\textbf{Design choice}} & \textbf{ExFM (Meta)} & \textbf{LoopFM (Meta)} & \textbf{Rec-Distill (ByteDance)} & \textbf{\method (Tencent)} \\
\midrule
\textbf{Source} & \textit{Number of Teachers} & 1 & 1 & 1 & 3 \\
\midrule
\multirow{3}{*}{\textbf{Logit}} & \textit{Auxiliary Distillation} & \ding{51} & \ding{51} & \ding{51} & \ding{51} \\
& \textit{Debiasing Distillation} & \ding{51} & \ding{55} & \ding{55} & \ding{51} \\
& \textit{Divergence} & FKL & FKL & FKL & A-JSD \\
\midrule
\multirow{2}{*}{\textbf{Representation}} & \textit{Hidden State} & \ding{55} & Serving Inputs & \ding{55} & Supervision \\
& \textit{Contrastive Distillation} & \ding{55} & \ding{55} & \ding{55} & \ding{51} \\
\bottomrule
\end{tabularx}
\par\smallskip
\begin{minipage}{\linewidth}\footnotesize\raggedright
\end{minipage}
\endgroup
\end{table}

\section{Conclusion}\label{sec:conclusion}
Recommender systems are essential to online services, yet their real-time serving requirements constrain the size of models that can be deployed. 
Inspired by the emergent capabilities observed in scaled LLMs, this report investigates whether model scaling can similarly enhance industrial recommendation under practical online-serving constraints.
We introduce Advertising Model Scaling for Knowledge Distillation (\method), a comprehensive teacher--student distillation architecture for studying model scaling and transferring the teacher capabilities to an online-serving student.

\noindent
Within \method, we explore three complementary scaling strategies. The \TT increases model capacity under the target scenario and training paradigm; the all-scenario \DT incorporates data from multiple advertising scenarios; and \WT uses globally shuffled, multi-epoch cross-scenario training to capture stable user preferences. 
We then develop a practical distillation framework that caches teacher logits and quantized hidden states, uses teacher-specific auxiliary towers and teacher debiasing to manage teacher supervision, refines logit-level objectives, and transfers intermediate representations through teacher-specific MoE translators and contrastive learning.

\noindent
Experiments on Tencent Ads demonstrate the effectiveness of the proposed \method. 
Combining all proposed components achieves the highest overall AUC lift of 0.3404 across the four WeChat Moments conversion tasks. 
In the AUC transfer-rate experiment, progressively incorporating the proposed components and expanding the teacher ensemble from a single teacher to three teachers increases the AUC transfer rate from 37\% to 73\%.
Online user-level A/B tests further yield positive GMV gains across all five pCVR scenarios, ranging from 0.6\% to 4.3\%. 
Overall, \method provides a practical approach to transferring capabilities from scaled Teachers to online recommender systems, offering valuable insights for future research and industrial practice.

\newpage

\bibliographystyle{abbrvnat}
\nobibliography*
\bibliography{bibtex}

@article{liu2024deepseek,
  title={Deepseek-v3 technical report},
  author={Liu, Aixin and Feng, Bei and Xue, Bing and Wang, Bingxuan and Wu, Bochao and Lu, Chengda and Zhao, Chenggang and Deng, Chengqi and Zhang, Chenyu and Ruan, Chong and others},
  journal={arXiv preprint arXiv:2412.19437},
  year={2024}
}

@article{achiam2023gpt,
  title={Gpt-4 technical report},
  author={Achiam, Josh and Adler, Steven and Agarwal, Sandhini and Ahmad, Lama and Akkaya, Ilge and Aleman, Florencia Leoni and Almeida, Diogo and Altenschmidt, Janko and Altman, Sam and Anadkat, Shyamal and others},
  journal={arXiv preprint arXiv:2303.08774},
  year={2023}
}

@inproceedings{chang2022distilhubert,
  title={Distilhubert: Speech representation learning by layer-wise distillation of hidden-unit bert},
  author={Chang, Heng-Jui and Yang, Shu-wen and Lee, Hung-yi},
  booktitle={ICASSP 2022-2022 IEEE international conference on acoustics, speech and signal processing (ICASSP)},
  pages={7087--7091},
  year={2022},
  organization={IEEE}
}

@inproceedings{ranzinger2024radio,
  title={Am-radio: Agglomerative vision foundation model reduce all domains into one},
  author={Ranzinger, Mike and Heinrich, Greg and Kautz, Jan and Molchanov, Pavlo},
  booktitle={2024 IEEE/CVF Conference on Computer Vision and Pattern Recognition (CVPR)},
  pages={12490--12500},
  year={2024},
  organization={IEEE}
}

@article{gou2021knowledge,
  title={Knowledge distillation: A survey},
  author={Gou, Jianping and Yu, Baosheng and Maybank, Stephen J and Tao, Dacheng},
  journal={International journal of computer vision},
  volume={129},
  number={6},
  pages={1789--1819},
  year={2021},
  publisher={Springer}
}

@article{wang2021knowledge,
  title={Knowledge distillation and student-teacher learning for visual intelligence: A review and new outlooks},
  author={Wang, Lin and Yoon, Kuk-Jin},
  journal={IEEE transactions on pattern analysis and machine intelligence},
  volume={44},
  number={6},
  pages={3048--3068},
  year={2021},
  publisher={IEEE}
}

@article{ning2026multi,
  title={Multi-Teacher Reasoning Distillation for LLM Recommendation with Self-Exploration},
  author={Ning, Liangbo and Liang, Siyuan and Zhou, Yi and Zhang, Yifeng and Li, Qing and Fan, Wenqi and Tao, Dacheng},
  journal={arXiv preprint arXiv:2611.02457},
  year={2026}
}

@article{ko2024distillm,
  title={Distillm: Towards streamlined distillation for large language models},
  author={Ko, Jongwoo and Kim, Sungnyun and Chen, Tianyi and Yun, Se-Young},
  journal={arXiv preprint arXiv:2402.03898},
  year={2024}
}

@article{recommendation2025external,
  title={External Large Foundation Model: How to Efficiently Serve Trillions of Parameters for Online Ads Recommendation},
  author={Recommendation, Ads},
  journal={arXiv preprint arXiv:2502.17494},
  year={2025}
}

@article{zheng2026loopfm,
  title={Loopfm: Learning from historical representations of foundation model for recommendation},
  author={Zheng, Hua and Jiang, Shali and Liu, Boyang and Chen, Laming and Lov, Kenny and Xu, Chuanqi and Ding, Lisang and Zhou, Qinghai and Cui, Can and Liu, Xiaolong and others},
  journal={arXiv preprint arXiv:2605.29280},
  year={2026}
}

@article{ding2026rec,
  title={Rec-Distill: An Industrial Distillation Pipeline for Large-Scale Recommendation Models},
  author={Ding, Haoran and Zhao, Wenlin and Jiang, Yuchen and Li, Juren and Zhu, Jie and Li, Xinchun and Zhao, Yishujie and Zhang, Yi and Qiao, Ao and Dong, Jianhui and others},
  journal={arXiv preprint arXiv:2605.29755},
  year={2026}
}

@inproceedings{liu2026solaris,
  title={SOLARIS: Speculative offloading of latent-based representation for inference scaling},
  author={Liu, Zikun and Luo, Liang and Li, Qianru and Zhang, Zhengyu and Ling, Wei and Shen, Jingyi and Chen, Zeliang and Huang, Yaning and Huang, Jingxian and Aboelela, Abdallah and others},
  booktitle={Proceedings of the 49th International ACM SIGIR Conference on Research and Development in Information Retrieval},
  pages={4769--4774},
  year={2026}
}

@inproceedings{huang2026mixformer,
author = {Huang, Xu and Zhang, Hao and Fan, Zhifang and Huang, Yunwen and Wei, Zhuoxing and Chai, Zheng and Ni, Jinan and Zheng, Yuchao and Chen, Qiwei},
title = {MixFormer: Co-Scaling Up Dense and Sequence in Industrial Recommenders},
year = {2026},
booktitle = {Proceedings of the 32nd ACM SIGKDD Conference on Knowledge Discovery and Data Mining V.2},
pages = {7422–7431},
series = {KDD '26}
}

@inproceedings{guo2021we,
  title={We know what you want: An advertising strategy recommender system for online advertising},
  author={Guo, Liyi and Jin, Junqi and Zhang, Haoqi and Zheng, Zhenzhe and Yang, Zhiye and Xing, Zhizhuang and Pan, Fei and Niu, Lvyin and Wu, Fan and Xu, Haiyang and others},
  booktitle={Proceedings of the 27th ACM SIGKDD conference on knowledge discovery \& data mining},
  pages={2919--2927},
  year={2021}
}

@article{zhao2024recommender,
  title={Recommender systems in the era of large language models (llms)},
  author={Zhao, Zihuai and Fan, Wenqi and Li, Jiatong and Liu, Yunqing and Mei, Xiaowei and Wang, Yiqi and Wen, Zhen and Wang, Fei and Zhao, Xiangyu and Tang, Jiliang and others},
  journal={IEEE Transactions on Knowledge and Data Engineering},
  volume={36},
  number={11},
  pages={6889--6907},
  year={2024},
  publisher={IEEE}
}

@inproceedings{huang2015tencentrec,
  title={Tencentrec: Real-time stream recommendation in practice},
  author={Huang, Yanxiang and Cui, Bin and Zhang, Wenyu and Jiang, Jie and Xu, Ying},
  booktitle={Proceedings of the 2015 ACM SIGMOD international conference on management of data},
  pages={227--238},
  year={2015}
}

@article{hu2025practice,
  title={Practice on Long Behavior Sequence Modeling in Tencent Advertising},
  author={Hu, Xian and Yue, Ming and Feng, Zhixiang and Pan, Junwei and Zhai, Junjie and Wang, Ximei and Miao, Xinrui and Li, Qian and Liu, Xun and Zhang, Shangyu and others},
  journal={arXiv preprint arXiv:2510.21714},
  year={2025}
}

@article{yuan2022tenrec,
  title={Tenrec: A large-scale multipurpose benchmark dataset for recommender systems},
  author={Yuan, Guanghu and Yuan, Fajie and Li, Yudong and Kong, Beibei and Li, Shujie and Chen, Lei and Yang, Min and Yu, Chenyun and Hu, Bo and Li, Zang and others},
  journal={Advances in Neural Information Processing Systems},
  volume={35},
  pages={11480--11493},
  year={2022}
}

@article{zhu2026usdb,
  title={USDB: Scaling Storage for Next-Generation Recommender Systems at ByteDance},
  author={Zhu, Xiaoran and Cai, Jieming and Yu, Weiping and Chen, Xi and Cai, Shu and Li, Jiahao and Xiao, Yifan and Deng, Yan and Zhou, Yisha and Lin, Yu and others},
  journal={arXiv preprint arXiv:2611.02618},
  year={2026}
}

@inproceedings{zhu2025rankmixer,
  title={Rankmixer: Scaling up ranking models in industrial recommenders},
  author={Zhu, Jie and Fan, Zhifang and Zhu, Xiaoxie and Jiang, Yuchen and Wang, Hangyu and Han, Xintian and Ding, Haoran and Wang, Xinmin and Zhao, Wenlin and Gong, Zhen and others},
  booktitle={Proceedings of the 34th ACM International Conference on Information and Knowledge Management},
  pages={6309--6316},
  year={2025}
}

@inproceedings{chai2025longer,
  title={Longer: Scaling up long sequence modeling in industrial recommenders},
  author={Chai, Zheng and Ren, Qin and Xiao, Xijun and Yang, Huizhi and Han, Bo and Zhang, Sijun and Chen, Di and Lu, Hui and Zhao, Wenlin and Yu, Lele and others},
  booktitle={Proceedings of the Nineteenth ACM Conference on Recommender Systems},
  pages={247--256},
  year={2025}
}

@article{guo2025deepseek,
  title={DeepSeek-R1 incentivizes reasoning in LLMs through reinforcement learning},
  author={Guo, Daya and Yang, Dejian and Zhang, Haowei and Song, Junxiao and Wang, Peiyi and Zhu, Qihao and Xu, Runxin and Zhang, Ruoyu and Ma, Shirong and Bi, Xiao and others},
  journal={Nature},
  volume={645},
  number={8081},
  pages={633--638},
  year={2025},
  publisher={Nature Publishing Group UK, London}
}

@article{xu2026deepseek,
  title={Deepseek-v4: Towards highly efficient million-token context intelligence},
  author={Xu, Anyi and Lin, Bangcai and Xue, Bing and Wang, Bingxuan and Xu, Bingzheng and Wu, Bochao and Zhang, Bowei and Lin, Chaofan and Dong, Chen and Ling, Chenchen and others},
  journal={arXiv preprint arXiv:2606.19348},
  year={2026}
}

@article{xu2026deepseek2,
  title={Deepseek-v4.1-flash: Pushing the limits of kv cache compression},
  author={Xu, Anyi and Li, B and Lin, Bangcai and Xue, Bing and Xian, BingCheng and Xu, Bingzheng and Wu, Bochao and Zhang, Bowei and Deng, Boyi and Yu, CC and others},
  journal={arXiv preprint arXiv:2609.19969},
  year={2026}
}

@inproceedings{rosales2012post,
  title={Post-click conversion modeling and analysis for non-guaranteed delivery display advertising},
  author={Rosales, R{\'o}mer and Cheng, Haibin and Manavoglu, Eren},
  booktitle={Proceedings of the fifth ACM international conference on Web search and data mining},
  pages={293--302},
  year={2012}
}

@inproceedings{wen2020entire,
  title={Entire space multi-task modeling via post-click behavior decomposition for conversion rate prediction},
  author={Wen, Hong and Zhang, Jing and Wang, Yuan and Lv, Fuyu and Bao, Wentian and Lin, Quan and Yang, Keping},
  booktitle={Proceedings of the 43rd International ACM SIGIR conference on research and development in Information Retrieval},
  pages={2377--2386},
  year={2020}
}

@inproceedings{jiang2026tokenmixer,
  title={Tokenmixer-large: Scaling up large ranking models in industrial recommenders},
  author={Jiang, Yuchen and Zhu, Jie and Han, Xintian and Lu, Hui and Bai, Kunmin and Yang, Mingyu and Wu, Shikang and Zhang, Ruihao and Zhao, Wenlin and Bai, Shipeng and others},
  booktitle={Proceedings of the 32nd ACM SIGKDD Conference on Knowledge Discovery and Data Mining V. 2},
  pages={7489--7500},
  year={2026}
}

@inproceedings{chapelle2014modeling,
  title={Modeling delayed feedback in display advertising},
  author={Chapelle, Olivier},
  booktitle={Proceedings of the 20th ACM SIGKDD international conference on Knowledge discovery and data mining},
  pages={1097--1105},
  year={2014}
}

@article{mansourian2025comprehensive,
  title={A comprehensive survey on knowledge distillation},
  author={Mansourian, Amir M and Ahmadi, Rozhan and Ghafouri, Masoud and Babaei, Amir Mohammad and Golezani, Elaheh Badali and Ghamchi, Zeynab Yasamani and Ramezanian, Vida and Taherian, Alireza and Dinashi, Kimia and Miri, Amirali and others},
  journal={arXiv preprint arXiv:2503.12067},
  year={2025}
}

@article{vaswani2017attention,
  title={Attention is all you need},
  author={Vaswani, Ashish and Shazeer, Noam and Parmar, Niki and Uszkoreit, Jakob and Jones, Llion and Gomez, Aidan N and Kaiser, {\L}ukasz and Polosukhin, Illia},
  journal={Advances in neural information processing systems},
  volume={30},
  year={2017}
}

@inproceedings{sun2025knowledge,
  title={Knowledge distillation with refined logits},
  author={Sun, Wujie and Chen, Defang and Lyu, Siwei and Chen, Genlang and Chen, Chun and Wang, Can},
  booktitle={2025 IEEE/CVF International Conference on Computer Vision (ICCV)},
  pages={1110--1119},
  year={2025},
  organization={IEEE}
}

@article{sagi2018ensemble,
  title={Ensemble learning: A survey},
  author={Sagi, Omer and Rokach, Lior},
  journal={Wiley interdisciplinary reviews: data mining and knowledge discovery},
  volume={8},
  number={4},
  pages={e1249},
  year={2018},
  publisher={Wiley Online Library}
}

@inproceedings{shen2019meal,
  title={Meal: Multi-model ensemble via adversarial learning},
  author={Shen, Zhiqiang and He, Zhankui and Xue, Xiangyang},
  booktitle={Proceedings of the AAAI conference on artificial intelligence},
  volume={33},
  number={01},
  pages={4886--4893},
  year={2019}
}

@article{cui2024decoupled,
  title={Decoupled kullback-leibler divergence loss},
  author={Cui, Jiequan and Tian, Zhuotao and Zhong, Zhisheng and Qi, Xiaojuan and Yu, Bei and Zhang, Hanwang},
  journal={Advances in Neural Information Processing Systems},
  volume={37},
  pages={74461--74486},
  year={2024}
}

@article{zhang2023properties,
  title={On the properties of kullback-leibler divergence between multivariate gaussian distributions},
  author={Zhang, Yufeng and Pan, Jialu and Li, Li Ken and Liu, Wanwei and Chen, Zhenbang and Liu, Xinwang and Wang, Ji},
  journal={Advances in neural information processing systems},
  volume={36},
  pages={58152--58165},
  year={2023}
}

@article{li2026rethinking,
  title={Rethinking on-policy distillation of large language models: Phenomenology, mechanism, and recipe},
  author={Li, Yaxuan and Zuo, Yuxin and He, Bingxiang and Zhang, Jinqian and Xiao, Chaojun and Qian, Cheng and Yu, Tianyu and Gao, Huan-ang and Yang, Wenkai and Liu, Zhiyuan and others},
  journal={arXiv preprint arXiv:2604.13016},
  year={2026}
}

@article{song2026survey,
  title={A survey of on-policy distillation for large language models},
  author={Song, Mingyang and Zheng, Mao},
  journal={arXiv preprint arXiv:2604.00626},
  year={2026}
}

@inproceedings{peng2019correlation,
  title={Correlation congruence for knowledge distillation},
  author={Peng, Baoyun and Jin, Xiao and Liu, Jiaheng and Li, Dongsheng and Wu, Yichao and Liu, Yu and Zhou, Shunfeng and Zhang, Zhaoning},
  booktitle={Proceedings of the IEEE/CVF international conference on computer vision},
  pages={5007--5016},
  year={2019}
}

@inproceedings{liu2021exploring,
  title={Exploring inter-channel correlation for diversity-preserved knowledge distillation},
  author={Liu, Li and Huang, Qingle and Lin, Sihao and Xie, Hongwei and Wang, Bing and Chang, Xiaojun and Liang, Xiaodan},
  booktitle={2021 IEEE/CVF International Conference on Computer Vision (ICCV)},
  pages={8251--8260},
  year={2021},
  organization={IEEE}
}

@inproceedings{agarwal2024policy,
  title={On-policy distillation of language models: Learning from self-generated mistakes},
  author={Agarwal, Rishabh and Vieillard, Nino and Zhou, Yongchao and Stanczyk, Piotr and Ramos Garea, Sabela and Geist, Matthieu and Bachem, Olivier},
  booktitle={International Conference on Learning Representations},
  volume={2024},
  pages={21246--21263},
  year={2024}
}

@article{fu2026revisiting,
  title={Revisiting on-policy distillation: Empirical failure modes and simple fixes},
  author={Fu, Yuqian and Huang, Haohuan and Jiang, Kaiwen and Liu, Jiacai and Jiang, Zhuo and Zhu, Yuanheng and Zhao, Dongbin},
  journal={arXiv preprint arXiv:2603.25562},
  year={2026}
}

@article{englesson2021generalized,
  title={Generalized jensen-shannon divergence loss for learning with noisy labels},
  author={Englesson, Erik and Azizpour, Hossein},
  journal={Advances in Neural Information Processing Systems},
  volume={34},
  pages={30284--30297},
  year={2021}
}

@incollection{gholami2022survey,
  title={A survey of quantization methods for efficient neural network inference},
  author={Gholami, Amir and Kim, Sehoon and Dong, Zhen and Yao, Zhewei and Mahoney, Michael W and Keutzer, Kurt},
  booktitle={Low-power computer vision},
  pages={291--326},
  year={2022},
  publisher={Chapman and Hall/CRC}
}

@article{park2021learning,
  title={Learning student-friendly teacher networks for knowledge distillation},
  author={Park, Dae Young and Cha, Moon-Hyun and Kim, Daesin and Han, Bohyung and others},
  journal={Advances in neural information processing systems},
  volume={34},
  pages={13292--13303},
  year={2021}
}

@article{zagoruyko2016paying,
  title={Paying more attention to attention: Improving the performance of convolutional neural networks via attention transfer},
  author={Zagoruyko, Sergey and Komodakis, Nikos},
  journal={arXiv preprint arXiv:1612.03928},
  year={2016}
}

@article{kim2018paraphrasing,
  title={Paraphrasing complex network: Network compression via factor transfer},
  author={Kim, Jangho and Park, SeongUk and Kwak, Nojun},
  journal={Advances in neural information processing systems},
  volume={31},
  year={2018}
}

@inproceedings{kang2020rrd,
  title={DE-RRD: A knowledge distillation framework for recommender system},
  author={Kang, SeongKu and Hwang, Junyoung and Kweon, Wonbin and Yu, Hwanjo},
  booktitle={Proceedings of the 29th ACM international conference on information \& knowledge management},
  pages={605--614},
  year={2020}
}

\clearpage

\clearpage

\section*{Authors and Contributions}
\addcontentsline{toc}{section}{Authors and Contributions}

\subsection*{Core Contributors}

\noindent
Jiahua Luo, Liangbo Ning, Jushuo Chen, Shuo Yang,
Lingyu Wu, Feng Zhang, Bo Fu, Anduin Jiang, Shijie Quan, Yafei Wang,
Linghan Zhang, Jieying Lin, Zhiyan Xiao, Tong Yu, 
Shudong Huang, and Jie Jiang

\subsection*{Contributors}

\noindent
Jiangwei Zeng, Ao Sun, Wenhao Zhang, Ze'en Xu,
Zijin Yang, Henghuan Wang, Zhenzhen Chai, Yunbin Tu, Chuntao Hu, Jinming Wang, Biao Li,
Zhen Zhang, Wenlin Dong, Fuhuai Liang, Anan Liu, Zhaoren Wu, Tingyu Jiang, Lifeng Wang, Chengguo Yin, Zhangbin Zhu, Lei Xiao, Haijie Gu,
Wenqi Fan, Xiangyu Zhao, and Xiuqiang He.

\end{document}